\pdfoutput=1
\documentclass[aps,prb,twocolumn,superscriptaddress,floatfix,longbibliography]{revtex4-2}

\usepackage{amsmath,amssymb,bm}
\usepackage{graphicx}

\usepackage{dcolumn}
\usepackage[colorlinks=true,linkcolor=blue,citecolor=blue,urlcolor=blue]{hyperref}

\newcommand{\vk}{\mathbf{k}}
\newcommand{\rvec}{\mathbf{r}}
\newcommand{\vG}{\mathbf{G}}
\newcommand{\vb}{\mathbf{b}}
\newcommand{\hk}{\hat{\mathbf{k}}}

\newcommand{\soc}{\mathrm{SOC}}

\makeatletter
\def\doauthor#1#2#3{%
  \ignorespaces#1\unskip\@listcomma
  \begingroup
   #3%
  \@if@empty{#2}{\endgroup{}{}}{\endgroup{\comma@space}{}\@author@notes{#2}}%
  \space \@listand
}
\def\@author@notes#1{\@author@notes@#1\@nil}
\def\@author@notes@{\@ifnextchar\@join\@author@notes@join\@author@notes@one}
\def\@author@notes@join\@join#1#2#3\@nil{%
  \@if@empty{#2}{\frontmatter@footnote{#3}}{\@author@notes{#2}\textsuperscript{,\,}\frontmatter@footnote{#3}}%
}
\def\@author@notes@one#1\@nil{\frontmatter@footnote{#1}}
\makeatother

\begin{document}

\title{Twist-angle and displacement-field tuning of Chern phases in spin-orbit-coupled twisted AAB monolayer-bilayer graphene}

\author{Lishuai Guo}
\thanks{These authors contributed equally to this work.}
\affiliation{School of Physics and Information Technology, Shaanxi Normal University, Xi'an 710119, China}
\affiliation{College of New Energy, Longdong University, Qingyang 745000, China}
\author{Yuncheng Mao}
\thanks{These authors contributed equally to this work.}
\email{yuncheng.mao@rub.de}
\affiliation{Research Center for Future Energy Materials and Systems,
Interdisciplinary Centre for Advanced Materials Simulation, Faculty of
Physics and Astronomy,
Ruhr University Bochum, Universit\"atsstra{\ss}e 150, Bochum 44801, Germany
}
\author{Wenliang Zhu}
\email{wlzhu@snnu.edu.cn}
\affiliation{School of Physics and Information Technology, Shaanxi Normal University, Xi'an 710119, China}
\author{Minghu Pan}
\email{minghupan@snnu.edu.cn}
\affiliation{School of Physics and Information Technology, Shaanxi Normal University, Xi'an 710119, China}

\date{\today}

\begin{abstract}
We investigate the electronic structure, band topology, van Hove singularities, and spin textures of twisted AAB trilayer graphene with proximity-induced spin--orbit coupling (SOC). The skew interlayer hopping \(\gamma_3\) induces trigonal warping and gives rise to three \(C_{3z}\)-related satellite Dirac points. The breaking of \(C_{2z}T\) symmetry permits nonzero valley Chern numbers, with the four low-energy bands carrying a total Chern number of \(-2\) in the \(K\) valley over a broad parameter range. Chern-number changes in units of one and three are consistent with band inversions at individual and threefold symmetry-related Dirac points, respectively, producing rich topological phase diagrams controlled by the twist angle, perpendicular displacement field, and SOC strength. At fixed twist angle and zero displacement field, increasing the Ising SOC drives the system through five phases that differ only in the Chern numbers of the two middle bands, whereas the Rashba SOC barely shifts the phase boundaries. SOC also reconstructs the van Hove singularities, and the displacement field moves symmetry-related groups of saddle points in energy and tunes van Hove singularities through the charge-neutrality energy. Furthermore, the two middle bands exhibit three \(C_{3z}\)-related regions of reversed out-of-plane spin polarization, accompanied by vortex-like, source-like, and sink-like in-plane spin patterns. The twist angle mainly modifies the spatial arrangement of these regions, Ising SOC controls their extent and connectivity, and the displacement field redistributes them between the inequivalent \(\bar K\) and \(\bar K'\) corners of the moir\'e Brillouin zone.
\end{abstract}

\maketitle

\section{Introduction}
\label{sec:intro}
Graphene and its moir\'e superlattices provide a platform for studying correlated and topological quantum phases, including correlated insulating states, superconductivity, and topologically nontrivial bands\cite{Cao2018,Cao2018_2,Polshyn2019,Sharpe2019,Jiang2019,Yankowitz2019,Wong2020,Zhou2021,Liu2021,Chou2022,Po2018,Xu2018,Isobe2018,Chou2022_2, mao2023supermoire, guerci2024chern, guerci2024nature}. 
In narrow moir\'e bands, the reduced kinetic energy enhances the relative importance of Coulomb interactions, allowing correlated phases to emerge even in the absence of an external magnetic field.
Correlated and superconducting phenomena have been observed in magic-angle twisted bilayer graphene (TBG), Bernal bilayer graphene, and rhombohedral trilayer graphene\cite{Cao2018,Cao2018_2,Polshyn2019,Sharpe2019,Chou2022,Chou2022_2,Li2024,Zhou2022,Yang2025,Chatterjee2022,Zhumagulov2024}. 
Their electronic properties can be tuned by gate voltage, strain, or twist angle, depending on the system. 
Experiments on TBG and twisted double bilayer graphene have shown that contact with monolayer tungsten diselenide ($\mathrm{WSe}_2$) induces spin--orbit coupling (SOC) through the proximity effect \cite{Arora2020,Zhang2023,Island2019,Wang2015,Wang2016,Wang2019}. 
The induced Ising and Rashba terms can lift spin degeneracy at generic momenta within each valley and modify the spin character and topology of the moir\'e bands.

Twisted monolayer--bilayer graphene (tMBG), also called twisted AAB trilayer graphene, consists of a graphene monolayer rotated by a small angle relative to a Bernal-stacked bilayer and reduces to AAB stacking in the zero-twist limit. Near $\theta\approx1.25^\circ$, transport experiments have revealed correlated insulators, orbital ferromagnetism, and quantum anomalous Hall states with Chern numbers $|C|=2$ and 1 that depend on the sign and magnitude of the perpendicular displacement field\cite{Chen2021,Polshyn2020,He2021,Polshyn2022}, together with displacement-field-tunable van Hove singularities\cite{Xu2021}. Continuum and tight-binding calculations relate these observations to narrow moir\'e bands with nonzero valley Chern numbers that can be tuned by the displacement field\cite{SuarezMorell2013,Liu2019,Park2020,Rademaker2020,Ma2021}. More recently, proximity coupling of tMBG to WSe$_2$ has been shown to reshape the electrical switching of its quantum anomalous Hall states\cite{Qin2026}, and Hartree--Fock calculations have shown that weak Ising and Rashba SOC change the spin character of its correlated states\cite{Park2026}. How proximity-induced SOC reorganizes the single-particle band topology, the van Hove singularities, and the momentum-space spin textures of the low-energy bands, and how this reorganization depends on the twist angle, the displacement field, and the SOC strengths, has, to our knowledge, not been mapped systematically.

Two features of the Bernal bilayer make this question nontrivial. First, the skew interlayer hopping $\gamma_3$ produces trigonal warping and three satellite Dirac points around the bilayer-derived Dirac point, so band inversions can occur either at a single Dirac point or simultaneously at three $C_{3z}$-related points. Second, the structural asymmetry between the monolayer and the bilayer breaks $C_{2z}\mathcal{T}$ symmetry within each valley, allowing individual moir\'e bands to carry nonzero Chern numbers, while a perpendicular displacement field shifts states of different layer character relative to each other and thereby moves these band inversions.

In this work, we use a continuum model of tMBG with proximity-induced Ising and Rashba SOC on the two outer graphene layers\cite{Chou2022,Li2019,Naimer2021,Zollner2023,David2019,Tan2024,Chou2024} and compute the Chern numbers of the four low-energy moir\'e bands as functions of twist angle, displacement field, and SOC strength. Topological transitions transfer Chern number between bands in units of one or three, corresponding to gap closings at a single Dirac point or at three $C_{3z}$-related Dirac points. The total Chern number of the four bands can change only where they touch the remote bands. It is $-2$ in the $K$ valley for all $\theta\geq1.11^\circ$, whereas at smaller angles such touchings produce regions with other totals, some of them again separated from the remote bands by finite gaps. At fixed twist angle and zero displacement field, the topology is controlled by the Ising SOC, which drives the four bands through five phases that differ only in the Chern numbers of the two middle bands, whereas the Rashba SOC barely moves the phase boundaries. SOC and the displacement field also reconstruct the van Hove singularities, and the two middle bands develop $C_{3z}$-symmetric regions of reversed spin polarization whose positions and extent are controlled by the twist angle, Ising SOC, and displacement field, and which mark where Chern number is transferred between these two bands. With increasing Ising SOC these regions grow from three small spots to most of the moir\'e Brillouin zone, and each SOC-driven transition occurs at their edges.

The paper is organized as follows. Section~\ref{sec:model} introduces the continuum model, its parameters, and the Wilson-loop calculation of the Chern numbers. Section~\ref{sec:results} presents the band topology and spin textures as functions of twist angle and displacement field and of the SOC strengths, followed by the band structures and the densities of states. Section~\ref{sec:conclusion} summarizes the results.

\section{Model and Methods}
\label{sec:model}

\subsection{Continuum Hamiltonian}

We consider a graphene monolayer placed on top of a Bernal (AB) stacked bilayer
and rotated by a small angle $\theta$ relative to it. The three layers are labeled
$l=1,2,3$ from top to bottom; layer~1 is the rotated monolayer and layers~2 and~3
form the Bernal bilayer, with the dimer sites $B_2$ and $A_3$ lying on top of each
other. In the limit $\theta\to0$ the structure reduces to AAB-stacked trilayer
graphene, so we refer to it as twisted AAB trilayer graphene. The trilayer is
encapsulated between two WSe$_2$ layers. Because the proximity effect is short
ranged, the induced spin-orbit coupling (SOC) is kept on the two outer layers
($l=1,3$) and neglected on the middle layer.

Within a generalized Bistritzer--MacDonald continuum model~\cite{Bistritzer2011},
the low-energy Hamiltonian of valley $\tau=\pm1$ ($K$ and $K'$) acts on spinors in
the basis $|l\rangle\otimes|\sigma\rangle\otimes|s\rangle$, where $\sigma=A,B$ is the
sublattice and $s=\uparrow,\downarrow$ the spin. Throughout, identity matrices in
layer, sublattice, and spin space are suppressed; for example, a spin-independent
term is understood to be multiplied by $s_0$. The Hamiltonian reads
\begin{equation}
\begin{split}
  H^{\tau} ={}& H^{\tau}_{\mathrm{MLG}}\oplus H^{\tau}_{\mathrm{BLG}}
  + \Big[\,|2\rangle\langle1|\,T^{\tau}(\rvec) + \mathrm{H.c.}\Big]\\
  &- V L_z + L_z^{2}\,h^{\tau}_{\soc},
\end{split}
  \label{eq:Htot}
\end{equation}
where $L_z=\mathrm{diag}(1,0,-1)$ acts in layer space. The first term describes the
rotated monolayer ($l=1$), $H^{\tau}_{\mathrm{MLG}} = h^{\tau}(\hk)$, and the
Bernal bilayer ($l=2,3$),
\begin{equation}
  H^{\tau}_{\mathrm{BLG}} =
  \begin{pmatrix}
    h^{\tau}(\hk) + \Delta\,\Pi_B & g^{\tau\dagger}(\hk)\\
    g^{\tau}(\hk) & h^{\tau}(\hk) + \Delta\,\Pi_A
  \end{pmatrix},
  \label{eq:Hsector}
\end{equation}
with $\hk=-i\nabla$. The two sectors are coupled only by the moir\'e tunneling
$T^{\tau}$ between the monolayer and the adjacent layer~2. The perpendicular
displacement field enters through the layer potential $-VL_z$, where $V$ is the
potential-energy offset of each outer layer relative to the middle one, so the total
potential difference between the outer layers is $2V$. The factor
$L_z^{2}=\mathrm{diag}(1,0,1)$ restricts the SOC to the outer layers. The explicit
$3\times3$ layer-matrix form of Eq.~(\ref{eq:Htot}) is given in
Appendix~\ref{app:matrix}.

In each layer, $\hk$ measures momentum from that layer's own Dirac point. The
relative displacement of the monolayer and bilayer Dirac points caused by the twist
is absorbed into the phases of $T^{\tau}$, Eq.~(\ref{eq:T}). The individual terms are
defined as follows.

\emph{Intralayer term.} The Dirac Hamiltonian of a single layer is
\begin{equation}
  h^{\tau}(\vk) = \hbar v_F\,\boldsymbol{\sigma}^{\tau}\!\cdot\vk
  = \hbar v_F
  \begin{pmatrix} 0 & \kappa\\ \kappa^{*} & 0\end{pmatrix},
  \label{eq:hD}
\end{equation}
with $\boldsymbol{\sigma}^{\tau}=(\tau\sigma_x,\sigma_y)$, $\kappa\equiv\tau k_x-ik_y$,
and $\sigma_{x,y,z}$ the Pauli matrices in sublattice space. The small rotation of
the Pauli matrices by $\pm\theta/2$ in the two sectors is neglected.

\emph{Bernal interlayer coupling.} The coupling from layer~2 to layer~3 (rows
$A_3,B_3$, columns $A_2,B_2$) is~\cite{McCann2013}
\begin{equation}
  g^{\tau}(\vk) =
  \begin{pmatrix}
    -\hbar v_4\,\kappa^{*} & \gamma_1\\
    \hbar v_3\,\kappa & -\hbar v_4\,\kappa^{*}
  \end{pmatrix},
  \label{eq:g}
\end{equation}
with $\hbar v_i = 3a_0\gamma_i/2$ ($i=3,4$) and $a_0=0.142$~nm the carbon--carbon
distance. The vertical hopping $\gamma_1$ couples the dimer sites $B_2$ and $A_3$.
The skew hopping $\gamma_3$ couples the non-dimer sites $A_2$ and $B_3$ and produces
trigonal warping. The hopping $\gamma_4$ couples dimer and non-dimer sites and
produces electron--hole asymmetry. The $\gamma_3$ term carries the opposite
chirality ($\kappa$) to the $\gamma_4$ terms ($\kappa^{*}$), as required by the
threefold rotation symmetry $C_{3z}$ of the Bernal bilayer.

\emph{Onsite energy.} $\Pi_{A,B}=(\sigma_0\pm\sigma_z)/2$ project onto the $A$ and
$B$ sublattices, so the term $\Delta$ raises the energy of the dimer sites $B_2$
and $A_3$ relative to the non-dimer sites.

\emph{Moir\'e tunneling.} The tunneling from layer~1 to layer~2 is
\begin{subequations}
\label{eq:T}
\begin{align}
  T^{\tau}(\rvec) &= \sum_{j=0}^{2} t^{\tau}_{j}\, e^{-i\tau\mathbf{q}_j\cdot\rvec},\\
  t^{\tau}_{j} &= w_0\sigma_0 + w_1\!\left[\cos\!\frac{2\pi j}{3}\,\sigma_x
  + \tau\sin\!\frac{2\pi j}{3}\,\sigma_y\right],
\end{align}
\end{subequations}
where the momentum transfers are related by $C_{3z}$,
\begin{equation}
  \mathbf{q}_j = R\!\left(\tfrac{2\pi j}{3}\right)\mathbf{q}_0,\qquad
  \mathbf{q}_0 = k_\theta\,(0,-1),\qquad
  k_\theta = \frac{4\pi}{3a_M},
  \label{eq:q}
\end{equation}
with $R(\varphi)$ the counterclockwise rotation by $\varphi$,
$a_M = a/[2\sin(\theta/2)]$ the moir\'e period, and $a=\sqrt3a_0$ the graphene
lattice constant. Rotating $\mathbf{q}_j$ by $2\pi/3$ together with the phase
$2\pi j/3$ in $t^{\tau}_j$ makes the $C_{3z}$ symmetry manifest. The differences
$\vb_1=\mathbf{q}_1-\mathbf{q}_0=\sqrt3k_\theta(\tfrac12,\tfrac{\sqrt3}{2})$ and
$\vb_2=\mathbf{q}_2-\mathbf{q}_0=\sqrt3k_\theta(-\tfrac12,\tfrac{\sqrt3}{2})$ are the
primitive moir\'e reciprocal-lattice vectors. The parameters $w_0$ and $w_1$ are the
intra- and inter-sublattice (AA and AB) tunneling amplitudes, both positive;
lattice relaxation gives $w_0<w_1$. The monolayer and bilayer Dirac points lie at two adjacent corners
of the moir\'e Brillouin zone (mBZ), separated by $\tau\mathbf{q}_0$; their positions in
crystal momentum are given in Appendix~\ref{app:matrix}.

\emph{Spin-orbit coupling.} The WSe$_2$ layers induce Ising and Rashba SOC on the
outer graphene layers~\cite{Gmitra2015},
\begin{equation}
  h^{\tau}_{\soc} = \frac{\lambda_I}{2}\,\tau s_z
  + \frac{\lambda_R}{2}\,\hat{\mathbf{z}}\cdot\big(\boldsymbol{\sigma}^{\tau}\times\mathbf{s}\big),
  \label{eq:hsoc}
\end{equation}
where $\mathbf{s}=(s_x,s_y,s_z)$ are the Pauli matrices in spin space and
$\hat{\mathbf{z}}\cdot(\boldsymbol{\sigma}^{\tau}\times\mathbf{s})
=\tau\sigma_x s_y-\sigma_y s_x$. The layer factor $L_z^{2}$ in Eq.~(\ref{eq:Htot})
corresponds to SOC of equal strength and sign on layers~1 and~3, which we assume
for simplicity. SOC of opposite sign on the two outer layers is obtained by replacing
$L_z^{2}\to L_z$ in the corresponding term. Opposite-sign Ising SOC was reported for
bilayer graphene symmetrically encapsulated in WSe$_2$~\cite{Island2019}.

\emph{Symmetry.} In the absence of magnetic fields and magnetic order, the
Hamiltonian satisfies
$\mathcal{T}H^{\tau}(\vk)\mathcal{T}^{-1}=H^{-\tau}(-\vk)$ with
$\mathcal{T}=is_y\mathcal{K}$ and $\mathcal{K}$ complex conjugation, so time
reversal exchanges the two valleys and $E^{\tau}_n(\vk)=E^{-\tau}_n(-\vk)$.

We diagonalize $H^{\tau}$ in a plane-wave basis at each crystal momentum $\vk$ in
the mBZ. The basis, the high-symmetry points $\bar\Gamma$, $\bar K$, $\bar M$, and
$\bar K'$, and the plane-wave cutoffs are given in Appendix~\ref{app:matrix}. Charge
neutrality lies in the middle of the spectrum. Each valley hosts four low-energy
bands, two per spin, split by the SOC.

Unless stated otherwise we use the parameters of Table~\ref{tab:param}. The
intralayer and Bernal parameters correspond to $\gamma_0=2.61$~eV,
$\gamma_1=0.361$~eV (rounded to $360$~meV), $\gamma_3=0.283$~eV, and
$\gamma_4=0.138$~eV, with
$\hbar v_F=3a_0\gamma_0/2$~\cite{Jung2014}.

\begin{table}[b]
\caption{Parameters of the continuum model.}
\label{tab:param}
\begin{ruledtabular}
\begin{tabular}{lcl}
Quantity & Symbol & Value\\
\hline
Dirac velocity & $\hbar v_F$ & 555.93 meV\,nm\\
Vertical hopping & $\gamma_1$ & 360 meV\\
Skew hopping ($\gamma_3$) & $\hbar v_3$ & 60.28 meV\,nm\\
Skew hopping ($\gamma_4$) & $\hbar v_4$ & 29.39 meV\,nm\\
Dimer-site energy & $\Delta$ & 15 meV\\
AB tunneling & $w_1$ & 110 meV\\
AA tunneling & $w_0$ & $0.8\,w_1$\\
Ising / Rashba SOC & $\lambda_I,\ \lambda_R$ & 3 meV\\
\end{tabular}
\end{ruledtabular}
\end{table}

\subsection{Chern numbers}
\label{sec:chern}

To characterize the topological properties of the low-energy moir\'e
bands, we calculate the valley-resolved Chern number of each band,
\begin{equation}
C_n=\frac{1}{2\pi}\int_{\mathrm{mBZ}}d^2\mathbf{k}\,\Omega_n(\mathbf{k}),
\qquad
\Omega_n=\hat{\mathbf{z}}\cdot\nabla_{\mathbf{k}}\times\mathbf{A}_n,
\label{eq:chern_number}
\end{equation}
where $\mathbf{A}_n=-i\langle u_{n\mathbf{k}}|\nabla_{\mathbf{k}}u_{n\mathbf{k}}\rangle$
and $|u_{n\mathbf{k}}\rangle$ is the periodic part of the Bloch state
of the $n$th band. With this sign of the Berry connection, which is that
of the lattice formulation of Ref.~\cite{Fukui2005}, the overlaps in
Eq.~(\ref{eq:wilson}) below accumulate the phase
$\oint\mathbf{A}_n\cdot d\mathbf{k}$, and Eq.~(\ref{eq:wilson_winding})
gives $C_n$ directly. The other common convention,
$\mathbf{A}_n=i\langle u_{n\mathbf{k}}|\nabla_{\mathbf{k}}u_{n\mathbf{k}}\rangle$,
reverses the signs of all Chern numbers. Near the phase boundaries, the direct gaps inside the
four-band manifold become as small as $10^{-5}$~meV, and
Berry-curvature integration on a uniform momentum grid does not give
reliable integers. We therefore obtain $C_n$ from the winding of
adaptively refined Wilson loops~\cite{Yu2011,Soluyanov2011}, a method
also used for proximitized twisted bilayer graphene~\cite{Tan2024,Chou2024,Chou2020}.

We write $\mathbf{k}(s,t)=\mathbf{k}_0+s\,\mathbf{b}_1+t\,\mathbf{b}_2$
with $s,t\in[0,1)$. For a set $\mathcal{S}$ of bands, the Wilson loop
along $\mathbf{b}_2$ at fixed $s$ is
\begin{equation}
W_{\mathcal{S}}(s)=M(t_0,t_1)\,M(t_1,t_2)\cdots M(t_{N-1},t_N),
\label{eq:wilson}
\end{equation}
with $0=t_0<t_1<\dots<t_N=1$. Here $M(t,t')$ is the unitary part, from
the polar decomposition, of the overlap matrix $O_{\mathcal{S}}(t,t')$
with elements $\langle u_{m\mathbf{k}(s,t)}|u_{n\mathbf{k}(s,t')}\rangle$,
$m,n\in\mathcal{S}$. The state at $t_N=1$ is fixed by the periodic
gauge $u_{\mathbf{k}+\mathbf{b}_2}(\mathbf{G})=u_{\mathbf{k}}(\mathbf{G}+\mathbf{b}_2)$
of the plane-wave coefficients, so the spectrum of $W_{\mathcal{S}}(s)$ is
gauge invariant. Its eigenphases give the hybrid Wannier centers of the
bands in $\mathcal{S}$, and the Chern number is the winding of the sum
of the eigenphases, $\operatorname{Arg}\det W_{\mathcal{S}}(s)$, as $s$
runs over one period,
\begin{equation}
C_{\mathcal{S}}=\frac{1}{2\pi}\sum_{i=0}^{L-1}
\operatorname{Arg}\frac{\det W_{\mathcal{S}}(s_{i+1})}{\det W_{\mathcal{S}}(s_i)},
\qquad s_L\equiv s_0+1.
\label{eq:wilson_winding}
\end{equation}
Both the points $t_j$ along each loop and the loop positions $s_i$ are
refined adaptively. A segment of a loop is bisected while
$|\det O_{\mathcal{S}}|$ deviates from unity or a direct gap at its end
points is small, and a new loop is inserted between two neighbors while
$\operatorname{Arg}\det W_{\mathcal{S}}$ or the Wannier spectrum changes
between them by more than a threshold. We evaluate
Eq.~(\ref{eq:wilson_winding}) for each single band, for the lower and
upper pairs, and for all four bands, and accept a result only if the
windings are additive and each $C_n$ agrees modulo 3 with the $C_{3z}$
eigenvalues of the band at $\bar\Gamma$, $\bar K$, and
$\bar K'$~\cite{Fang2012}. The thresholds and convergence checks are
given in Appendix~\ref{app:wilson}.

The individual band Chern numbers are assigned only when the relevant
bands remain separated by finite direct gaps. At a topological phase
boundary, where a band gap closes, the corresponding individual Chern
numbers are not defined.

Because of time-reversal symmetry, the Chern numbers of the two valleys satisfy
$C_{n,K}=-C_{n,K'}$. In the following, we therefore present only the
results for the $K$ valley \cite{Ma2021,Liu2019}.

\section{Results and Discussion}
\label{sec:results}

\subsection{Band topology tuned by twist angle and displacement field}
\label{sec:thetaV}

\begin{figure*}[!htbp]
  \centering
  \includegraphics[width=\textwidth]{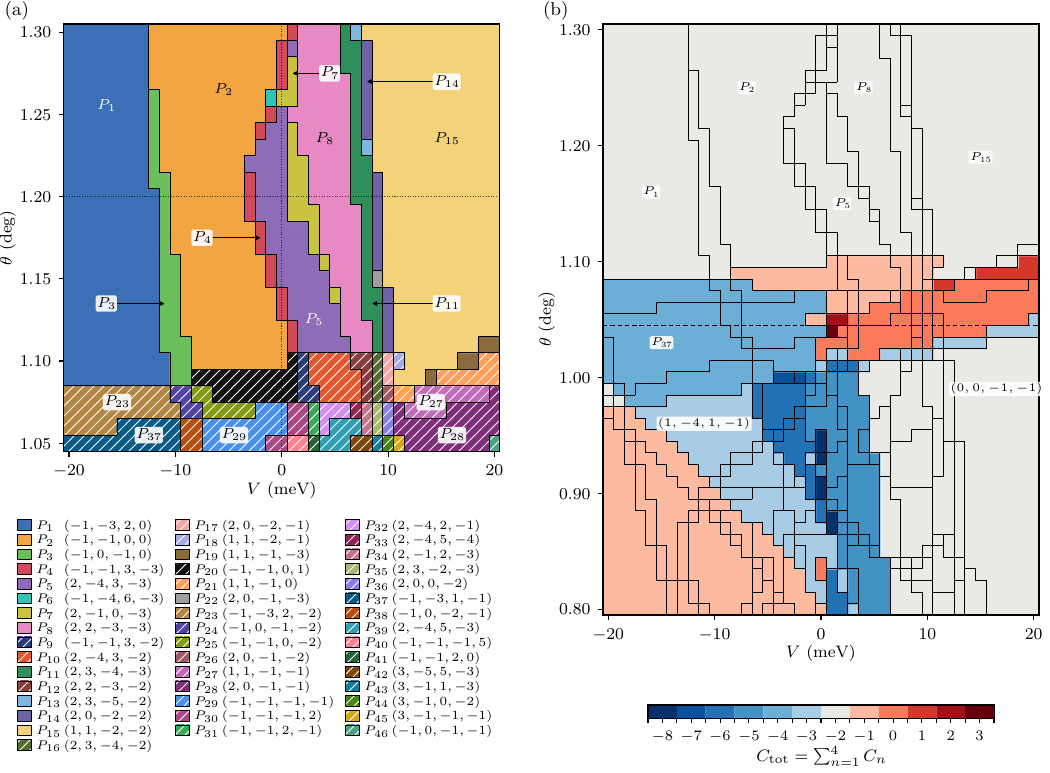}
  \caption{Topological phase diagram in the \(K\) valley as a function of the twist angle \(\theta\) and displacement-field potential \(V\), calculated for \(\lambda_I=\lambda_R=3~\mathrm{meV}\) on a grid of \(0.01^\circ\times1~\mathrm{meV}\) with \(-20\le V\le20~\mathrm{meV}\). (a) \(1.05^\circ\le\theta\le1.30^\circ\) (1066 points). Each color represents a distinct topological phase \(P_i\), characterized by the Chern-number sequence \((C_1,C_2,C_3,C_4)\) of the four low-energy moir\'e bands arranged in ascending order of energy. Hatched cells have \(C_{\mathrm{tot}}\neq-2\); the phases \(P_{23}\)--\(P_{46}\) occur only for \(\theta<1.10^\circ\). Dotted lines mark the cuts at \(\theta=1.20^\circ\) and \(V=0\). (b) \(0.80^\circ\le\theta\le1.30^\circ\) (2091 points), colored by the total Chern number \(C_{\mathrm{tot}}=\sum_{n=1}^{4}C_n\). Thin lines separate the 146 distinct phases; the largest are labeled by \(P_i\) as in (a) or by their Chern-number sequence. The dashed line marks the lower edge of (a).}
  \label{fig:phase}
\end{figure*}

Figure~\ref{fig:phase} shows the topological phase diagram of
the four low-energy moir\'e bands in the $K$ valley as functions of the
twist angle $\theta$ and perpendicular displacement-field potential
$V$, with $\lambda_I=\lambda_R=3~\mathrm{meV}$, obtained with the
Wilson-loop method of Sec.~\ref{sec:chern}.

Each topological phase is characterized by the Chern-number sequence
$(C_1,C_2,C_3,C_4)$, where the four low-energy moir\'e bands are ordered by increasing energy. Five extended phases occupy the largest regions of
Fig.~\ref{fig:phase}(a), $1.05^\circ\leq\theta\leq1.30^\circ$:
\begin{align}
P_1  &=(-1,-3, 2, 0), \nonumber\\
P_2  &=(-1,-1, 0, 0), \nonumber\\
P_5  &=( 2,-4, 3,-3), \nonumber\\
P_8  &=( 2, 2,-3,-3), \nonumber\\
P_{15}&=( 1, 1,-2,-2).
\label{eq:principal_chern_phases}
\end{align}
All five principal phases have the same total Chern number,
\begin{equation}
C_{\mathrm{tot}}
=
\sum_{n=1}^{4}C_n
=
-2.
\label{eq:total_chern}
\end{equation}
Over the full range of Fig.~\ref{fig:phase}(b), the phase $(0,0,-1,-1)$,
which also has $C_{\mathrm{tot}}=-2$ but occurs only for
$\theta\leq1.03^\circ$ and $V\geq12~\mathrm{meV}$, is extended as well:
it covers 168 grid points, more than $P_8$ (77) and $P_5$ (55).

\begin{figure*}[!htbp]
  \centering
  \includegraphics[width=\textwidth]{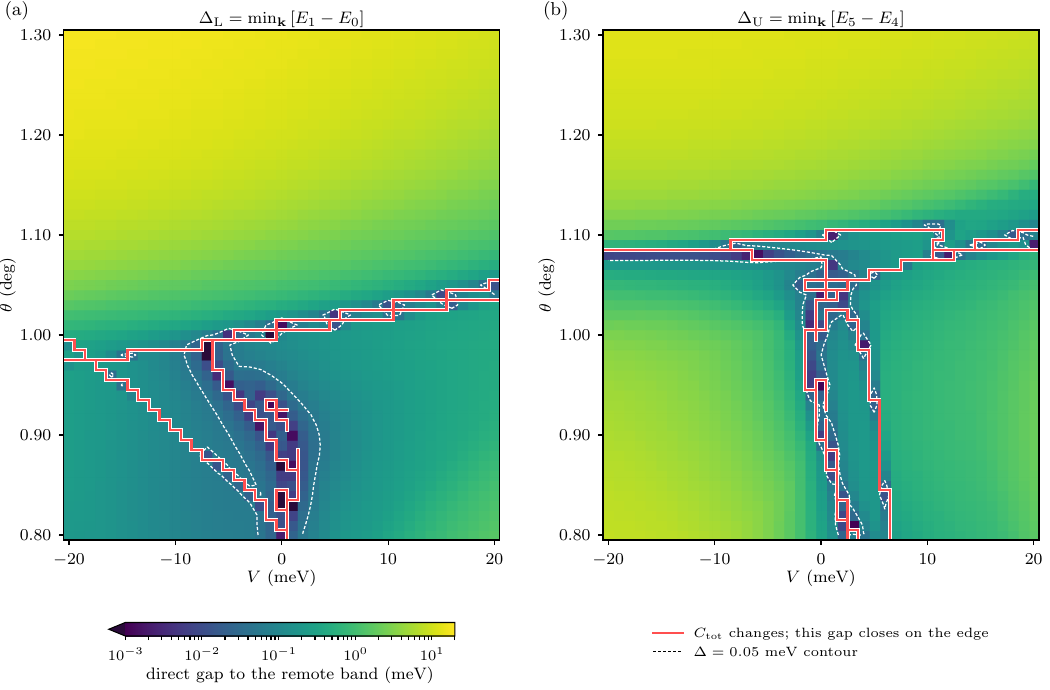}
  \caption{Minimum direct gaps between the four low-energy moir\'e bands and the remote bands in the \(K\) valley, on the grid of Fig.~\ref{fig:phase}(b) with \(\lambda_I=\lambda_R=3~\mathrm{meV}\). (a) \(\Delta_{\mathrm{L}}=\min_{\mathbf{k}}[E_1-E_0]\) between band 1 and the highest remote valence band. (b) \(\Delta_{\mathrm{U}}=\min_{\mathbf{k}}[E_5-E_4]\) between band 4 and the lowest remote conduction band. Red lines separate neighboring grid points between which \(C_{\mathrm{tot}}\) changes and along which this gap closes; the closings are located by minimizing the gap over \(\mathbf{k}\) and over the position between the two points (see text), and 15 pairs are marked in both panels. Dashed white lines enclose the regions where the gap is below \(0.05~\mathrm{meV}\). Gaps below \(10^{-3}~\mathrm{meV}\) share the darkest color.}
  \label{fig:remote}
\end{figure*}

A dense sequence of narrow intermediate phases appears near the phase
boundaries, particularly between $P_5$ and $P_8$ and between $P_8$
and $P_{15}$. These intermediate regions indicate that a transition
between two extended phases generally proceeds through several
successive gap closings and reopenings rather than through a single
band inversion. When $C_{\mathrm{tot}}=-2$ remains unchanged, these
transitions represent a redistribution of Chern numbers among the
four low-energy bands. Where $C_{\mathrm{tot}}\neq-2$, the four bands
have exchanged Chern number with the remote dispersive bands. The
exchange takes place on crossing a boundary at which band 1 or band 4
touches a remote band, and beyond it the new total persists as long as
the remote gaps stay open. For $\theta\geq1.11^\circ$ no such exchange
occurs, and every phase has $C_{\mathrm{tot}}=-2$. At
$\theta=1.10^\circ$, the sampled voltages with $C_{\mathrm{tot}}\neq-2$ are
$V=1,\ldots,11$, $19$, and $20$~meV; the closings that bound these
intervals lie at $V=0.95$, $11.21$, and $18.30$~meV. Below $1.10^\circ$, where the gap between the four-band manifold
and the remote bands nearly closes (Fig.~\ref{fig:remote}), such
exchanges become generic [Fig.~\ref{fig:phase}(b)]. For
$1.04^\circ\leq\theta\leq1.08^\circ$, every sampled point has
$C_{\mathrm{tot}}\neq-2$, mostly $C_{\mathrm{tot}}=-4$ at negative $V$
and $-1\leq C_{\mathrm{tot}}\leq0$ at positive $V$. Positive totals, up to
$C_{\mathrm{tot}}=3$ at $\theta=1.04^\circ$ and $V=1$~meV, occur on the grid
only for $1.04^\circ\leq\theta\leq1.10^\circ$. For
$\theta\leq1.03^\circ$, $C_{\mathrm{tot}}=-2$ is restored at large
positive $V$, mostly in the phase $(0,0,-1,-1)$, and at three sampled
points with $V\leq-19~\mathrm{meV}$ at $\theta=0.98^\circ$ and $0.99^\circ$;
for $\theta\leq0.97^\circ$ the four bands carry $C_{\mathrm{tot}}=-1$ at
large negative $V$. In between, the sampled totals range from $-8$ to
$0$. Between grid points, two closings in quick succession can produce
narrow intervals with other totals, for example $C_{\mathrm{tot}}=-2$ at
$\theta=1.08^\circ$ for $10.33<V<10.78$~meV and at $\theta=0.99^\circ$ for
$-0.63<V<-0.53$~meV, as direct calculations at $V=10.55$ and $-0.58$~meV
confirm. The 24 phases $P_{23}$--$P_{46}$ appear only for
$\theta<1.10^\circ$, and 100 further phases only for
$\theta<1.05^\circ$.

Figure~\ref{fig:remote} shows where these exchanges take place. It
displays the minimum direct gaps
$\Delta_{\mathrm{L}}=\min_{\mathbf{k}}[E_1-E_0]$ between band 1 and
the highest remote valence band and
$\Delta_{\mathrm{U}}=\min_{\mathbf{k}}[E_5-E_4]$ between band 4 and
the lowest remote conduction band over the grid of
Fig.~\ref{fig:phase}(b). Each gap is minimized on a $36\times36$ grid
in the mBZ, followed by local minimizations started from the smallest
grid values and from the smallest gaps found in the Wilson-loop
calculation. A $72\times72$ grid with more starting points changes the
gaps by at most $0.2~\mu$eV at 60 test points. Since
$C_{\mathrm{tot}}$ can change only when band 1 or band 4 touches a
remote band, $\Delta_{\mathrm{L}}$ or $\Delta_{\mathrm{U}}$ closes
between any two neighboring grid points across which $C_{\mathrm{tot}}$
changes (318 pairs). The Chern numbers at the two points do not tell
which gap closes: a change of $C_1$ can also come from a closing between
bands 1 and 2, and several closings can lie between two grid points. We
therefore locate the closings directly, minimizing each gap over
$\mathbf{k}$ and over the position on the straight line between the two
points, with exact derivatives of $H$ in $\mathbf{k}$ and $V$, a central
difference in $\theta$, and many starting points.
$\Delta_{\mathrm{L}}$ closes between 160 of these pairs and
$\Delta_{\mathrm{U}}$ between 173, both between 15 of them. At
$\theta=0.87^\circ$, for example, $\Delta_{\mathrm{L}}$ closes at
$V=1.06$ and $1.54$~meV and $\Delta_{\mathrm{U}}$ at $1.18$~meV.
Pairs of closings whose transfers cancel also occur between grid points
with equal $C_{\mathrm{tot}}$ (e.g., of $\Delta_{\mathrm{U}}$ at
$\theta=0.99^\circ$, $V=-0.63$ and $-0.53$~meV); Fig.~\ref{fig:remote}
does not mark them.
For 222 of the 318 pairs, a remote gap is below $0.05$~meV at one of the
points.

For $\theta\geq1.12^\circ$, both gaps remain open, with
$\Delta_{\mathrm{L}}\geq1.96$~meV and $\Delta_{\mathrm{U}}\geq0.24$~meV.
The region with $C_{\mathrm{tot}}=-2$ at large angles ends at
$\theta=1.09$--$1.11^\circ$ through a closing of $\Delta_{\mathrm{U}}$
that extends over the whole range of $V$ [Fig.~\ref{fig:remote}(b)].
$\Delta_{\mathrm{L}}$ closes
only for $\theta\leq1.06^\circ$ [Fig.~\ref{fig:remote}(a)]: along a line
that rises from $\theta\approx0.98$--$1.00^\circ$ at negative $V$ to
$\theta\approx1.05^\circ$ at $V=20$~meV, along a diagonal line that
bounds the region with $C_{\mathrm{tot}}=-1$ at large negative $V$,
and within a wedge at $-7\lesssim V\lesssim2$~meV below $\theta=1.00^\circ$.
Below $1.07^\circ$, the closings of $\Delta_{\mathrm{U}}$ are confined to
$-2\lesssim V\lesssim7$~meV; they include a short segment at
$\theta=0.84^\circ$--$0.85^\circ$ and $V\approx6$~meV, where
$\Delta_{\mathrm{L}}$ stays above $0.1$~meV. Most red edges (293 of 333) lie inside the
regions where the gap falls below $0.05$~meV or within one grid step of
them, counting diagonal neighbors. Away from these lines both gaps can be open while
$C_{\mathrm{tot}}\neq-2$: at $\theta=1.03^\circ$ and $V=-20$~meV,
$C_{\mathrm{tot}}=-4$ with $\Delta_{\mathrm{L}}=1.50$~meV and
$\Delta_{\mathrm{U}}=1.34$~meV. The total is conserved only along paths
on which both gaps stay open, so regions separated by a closing can carry
different totals. A closing at a $C_{3z}$-invariant momentum transfers
one unit of Chern number, whereas one at a generic momentum comes with
its two $C_{3z}$ partners and transfers three, and on every edge
the located closings account in this way for the change of
$C_{\mathrm{tot}}$. Where $C_{\mathrm{tot}}$ changes by one (98 pairs),
the gap closes at $\bar\Gamma$, and where it changes by three (136
pairs), mostly at a single generic triplet (132 pairs). Where it changes
by two (74 pairs), a closing at $\bar\Gamma$ or $\bar K'$ is accompanied
by a generic triplet that transfers three units in the opposite
direction. For $\Delta_{\mathrm{L}}$ they mostly form a compact cluster
around $\bar K'$, the Dirac point of the Bernal bilayer (39 pairs): the
three partners lie $7\times10^{-4}\,k_\theta$ from $\bar K'$ and close
at nearly the same parameters as the central point.

The two-dimensional phase diagram also makes it possible to
distinguish the effects of the two tuning parameters. Along a vertical
cut at fixed $V$, varying the twist angle drives a sequence of
topological transitions. Within the region $\theta\geq1.10^\circ$, a
horizontal cut at fixed $\theta$, along which the displacement-field
potential varies, produces a richer phase evolution: the horizontal
cuts there pass through 7--13 phase intervals and the vertical cuts
through at most eight (six at $V=0$, Appendix~\ref{app:spin}). Below
$1.10^\circ$, where the exchanges with the remote bands add many
transitions, the vertical cuts become richer; over the full range of
Fig.~\ref{fig:phase}(b) the cut at $V=0$ crosses 25 phase intervals.
To examine the electric-field dependence in more detail, we consider
a fixed-angle cut at $\theta=1.20^\circ$. As $V$ increases from
$-20$ to $20~\mathrm{meV}$, the system undergoes the sequence of
topological phase transitions
\begin{equation}
\begin{aligned}
P_1
&\rightarrow P_3
\rightarrow P_2
\rightarrow P_4
\rightarrow P_5
\rightarrow P_7 \\
&\rightarrow P_8
\rightarrow P_{11}
\rightarrow P_{14}
\rightarrow P_{15}.
\end{aligned}
\label{eq:voltage_phase_sequence}
\end{equation}
For example, the Chern-number configuration
\begin{equation}
(-1,0,-1,0),
\end{equation}
corresponding to $P_3$, occurs only at the sampled value
$V=-11~\mathrm{meV}$, between $P_1$ at $V=-12~\mathrm{meV}$ and $P_2$
at $V=-10~\mathrm{meV}$. All phases
encountered along this cut have $C_{\mathrm{tot}}=-2$, demonstrating
that the voltage-driven transitions at $\theta=1.20^\circ$ redistribute
Chern numbers within the four-band low-energy manifold. The
topological phases are relatively stable at sufficiently large
negative or positive values of $V$, whereas multiple transitions
occur in the intermediate-voltage region.

A characteristic feature of these phase diagrams is that the
individual band Chern numbers change predominantly in units of one or
three. Changes by one are consistent with a band inversion involving
a single moir\'e Dirac point. In contrast, changes by three are
consistent with simultaneous band inversions at the three
$C_{3z}$-related satellite Dirac points generated by the skew
interlayer hopping $\gamma_3$. Time-reversal symmetry requires the
corresponding bands in the $K'$ valley to carry the opposite Chern
numbers.

\begin{figure*}[!htbp]
  \centering
  \includegraphics[width=\textwidth]{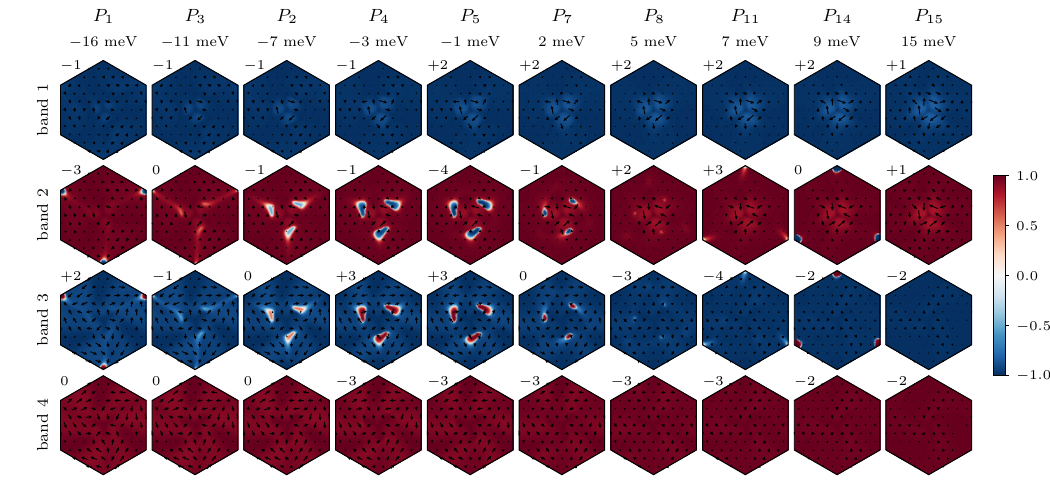}
  \caption{Momentum-resolved spin textures of the four low-energy moir\'e bands in the \(K\) valley for each topological phase along \(\theta=1.20^\circ\) [Eq.~(\ref{eq:voltage_phase_sequence})], with \(\lambda_I=\lambda_R=3~\mathrm{meV}\). Columns: the phases in order of increasing \(V\), each at the representative \(V\) given at the top. Rows: bands 1--4 in ascending order of energy. The color shows \(\langle s_z\rangle\) (not normalized), and the arrows show the in-plane components \((\langle s_x\rangle,\langle s_y\rangle)\) on a common scale. The number at the upper left of each panel is the Chern number \(C_n\) of the band. Each hexagon is the mBZ centered at \(\bar\Gamma\); its upper-right corner is \(\bar K\) and its lower-right corner \(\bar K'\).}
  \label{fig:spin}
\end{figure*}

To locate in the mBZ the band inversions behind the topological
transitions along $\theta=1.20^\circ$
[Eq.~(\ref{eq:voltage_phase_sequence})], we examine the spin character
of the four low-energy moir\'e bands. We calculate the momentum-resolved
spin expectation values
\begin{equation}
\left\langle s_{\alpha}\right\rangle_{n\mathbf{k}}
=
\left\langle u_{n\mathbf{k}}
\left|
s_{\alpha}
\right|
u_{n\mathbf{k}}
\right\rangle,
\qquad
\alpha=x,y,z,
\label{eq:spin_expectation}
\end{equation}
where $|u_{n\mathbf{k}}\rangle$ is the Bloch eigenstate of the $n$th
moir\'e band at momentum $\mathbf{k}$ and $s_{\alpha}$ is the
corresponding spin Pauli matrix.

Figure~\ref{fig:spin} shows these spin textures for every topological
phase met along the cut at $\theta=1.20^\circ$ in
Eq.~(\ref{eq:voltage_phase_sequence}), each at a representative $V$
inside its interval. The Ising SOC fixes the dominant spin of each band.
Bands 1 and 3 are mostly spin down and bands 2 and 4 mostly spin up; at
$V=15$~meV the averages of $\langle s_z\rangle$ over the mBZ are
$-0.97$, $0.97$, $-0.99$, and $0.99$. Bands 1 and 4 keep
$|\langle s_z\rangle|\geq0.82$ over the whole mBZ in all ten phases.
The Rashba SOC tilts the spins into the plane, and the in-plane spin
winds once around $\bar\Gamma$ in all four bands: on a circle of radius
$0.08\,k_\theta$ around $\bar\Gamma$ it forms vortices of opposite
circulation in bands 1 and 2 and a source and a sink in bands 3 and 4,
in all phases of Figs.~\ref{fig:spin}, \ref{fig:spin_soc}, and
\ref{fig:spin_twist}. Around $\bar K$ and $\bar K'$ the in-plane
patterns change between vortices, sources, and sinks with $V$,
$\lambda_I$, and $\theta$. In bands 1 and 2 it
is largest at $|\mathbf{k}-\bar\Gamma|\approx0.15\,k_\theta$ and grows
from $0.36$ to $0.56$ as $V$ increases from $-16$ to $15$~meV, whereas
in bands 3 and 4 its maximum decreases from $0.42$ to $0.22$.

Bands 2 and 3 contain regions of reversed out-of-plane spin. The
regions of the two bands coincide: inside them band 2 is spin down and
band 3 spin up, so the order of the two spin species is inverted, and
the Rashba SOC mixes them along the boundary, where
$|\langle s_z\rangle|$ is reduced. These regions cover less than 5\% of
the mBZ and move with $V$. In $P_1$ they lie at the corners $\bar K$,
the monolayer Dirac point, and in $P_3$ they shrink to small areas
there. In $P_2$, $P_4$, and $P_5$, three $C_{3z}$-related regions lie
inside the mBZ, at $0.3$--$0.5\,k_\theta$ from $\bar\Gamma$. They
shrink in $P_7$ and are absent in $P_8$. In $P_{11}$ and $P_{14}$ they
reappear at the corners $\bar K'$, the bilayer Dirac point, and in
$P_{15}$ both bands are polarized over the whole mBZ.

These regions locate the band inversions that transfer Chern number
between bands 2 and 3. At $V=-12$~meV, on the $P_1$ side of the
$P_1\to P_3$ boundary, the gap between the two bands is
$2\times10^{-5}$~meV at three $C_{3z}$-related momenta $0.06\,k_\theta$
from the $\bar K$ corners, where the regions of $P_1$ lie, and $C_2$ and
$C_3$ change by three. The interior regions of $P_7$ disappear at the
$P_7\to P_8$ transition. At $V=3$~meV the gap is $6\times10^{-3}$~meV at
$0.32\,k_\theta$ from $\bar\Gamma$, where these regions were located,
and $C_2$ and $C_3$ again change by three. At the $P_3\to P_2$ and
$P_8\to P_{11}$ transitions, in contrast, the gap closes at a single
$C_{3z}$-invariant momentum, $\bar K$ near $V=-10.8$~meV and $\bar K'$
near $V=7.0$~meV, respectively, and $C_2$ and $C_3$ change by one. The
spin textures thus show where in the mBZ the band inversions behind
the topological transitions take place. Their dependence on the SOC
strengths is discussed in Sec.~\ref{sec:soc} and their dependence on
the twist angle in Appendix~\ref{app:spin}.

\subsection{Band topology tuned by SOC}
\label{sec:soc}
\begin{figure}[!htbp]
  \centering
  \includegraphics[width=\columnwidth]{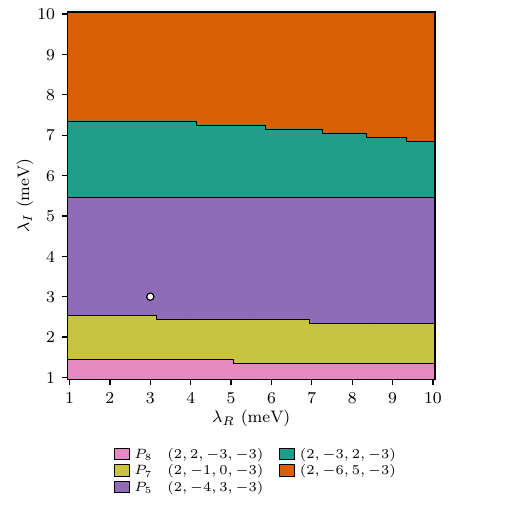}
  \caption{Topological phase diagram in the \(K\) valley as a function of
the Rashba and Ising SOC strengths \(\lambda_R\) and \(\lambda_I\), at
\(\theta=1.20^\circ\) and \(V=0\), calculated on a grid of
\(0.1~\mathrm{meV}\times0.1~\mathrm{meV}\) (8281 points). Each color
denotes a distinct topological phase, labeled by the Chern-number
sequence \((C_1,C_2,C_3,C_4)\) of the four low-energy moir\'e bands in
ascending order of energy; phases that also occur in
Fig.~\ref{fig:phase} keep their color and label \(P_i\). All points
have \(C_{\mathrm{tot}}=-2\). The circle marks
\(\lambda_I=\lambda_R=3~\mathrm{meV}\), used in the rest of this work.}
\label{fig:soc}
\end{figure}

To examine the influence of the proximity-induced SOC on the band
topology, we calculate the Chern numbers of the four low-energy moir\'e
bands at $\theta=1.20^\circ$ and $V=0$ for $\lambda_I$ and $\lambda_R$
between 1 and $10~\mathrm{meV}$ in steps of $0.1~\mathrm{meV}$. All
8281 points pass the acceptance conditions of
Appendix~\ref{app:wilson}, and recalculations with a larger basis and
with a different loop orientation reproduce their Chern numbers.
Figure~\ref{fig:soc} shows the resulting phase diagram. The nearly
horizontal phase boundaries indicate that the band topology is
controlled mainly by the Ising SOC strength $\lambda_I$. With
increasing $\lambda_I$, the Chern-number sequence evolves as
\begin{equation}
\begin{split}
&(2,2,-3,-3)
\rightarrow
(2,-1,0,-3)
\rightarrow
(2,-4,3,-3)\\
&\hspace{1.5cm}\rightarrow
(2,-3,2,-3)
\rightarrow
(2,-6,5,-3).
\end{split}
\label{eq:SOC_chern_sequence}
\end{equation}
The first three phases are $P_8$, $P_7$, and $P_5$ of
Fig.~\ref{fig:phase}; the last two do not occur there.
Throughout this evolution, the Chern numbers of the lowest and highest
bands remain fixed at $C_1=2$ and $C_4=-3$, respectively, and Chern
number is transferred only between the two middle bands, by three units
at three of the transitions and by one unit at the transition from
$(2,-4,3,-3)$ to $(2,-3,2,-3)$. In reverse order, $P_5\rightarrow
P_7\rightarrow P_8$ is also the part of
Eq.~(\ref{eq:voltage_phase_sequence}) between $V=0$ and
$3~\mathrm{meV}$, so that decreasing $\lambda_I$ at $V=0$ and
increasing $V$ at $\lambda_I=3~\mathrm{meV}$ lead through the same
phases.

The Rashba SOC only shifts the boundaries slightly. Midway between grid
points, they lie at $\lambda_I=1.45$ ($1.35$ for
$\lambda_R\ge5.1~\mathrm{meV}$), $2.55$--$2.35$, $5.45$, and
$7.35$--$6.85~\mathrm{meV}$ as $\lambda_R$ increases from 1 to
$10~\mathrm{meV}$; all but the third move down, by at most
$0.5~\mathrm{meV}$. For every $\lambda_R$ the phases follow the
sequence~(\ref{eq:SOC_chern_sequence}) monotonically in $\lambda_I$,
and no phase reappears. The parameters
$\lambda_I=\lambda_R=3~\mathrm{meV}$ used elsewhere in this work lie in
$P_5$, as in Fig.~\ref{fig:phase}, about $0.5~\mathrm{meV}$ above the
$P_7$--$P_5$ boundary. All phases in Fig.~\ref{fig:soc} have
$C_{\mathrm{tot}}=-2$: the four bands remain separated from the remote
bands by direct gaps of at least $5.6~\mathrm{meV}$ below and
$2.4~\mathrm{meV}$ above.

\begin{figure}[!htbp]
  \centering
  \includegraphics[width=\columnwidth]{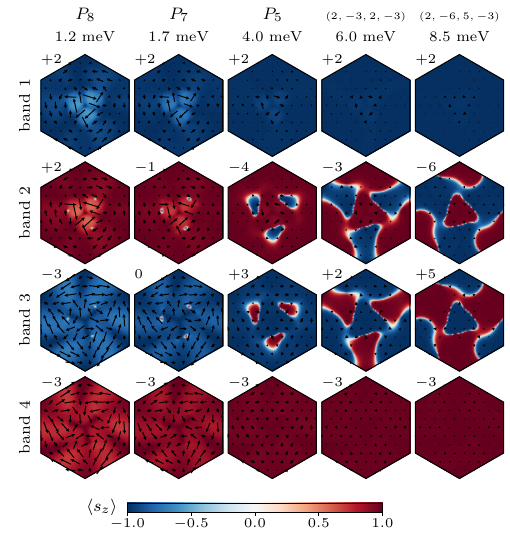}
  \caption{Momentum-resolved spin textures of the four low-energy moir\'e
  bands in the \(K\) valley for each phase of Fig.~\ref{fig:soc}, at
  \(\theta=1.20^\circ\), \(V=0\), and \(\lambda_R=3~\mathrm{meV}\).
  Columns: one value of \(\lambda_I\), given at the top, in each phase,
  in increasing order. Rows, colors, arrows, and the Chern numbers
  \(C_n\) at the upper left of each panel as in Fig.~\ref{fig:spin}.}
  \label{fig:spin_soc}
\end{figure}

Figure~\ref{fig:spin_soc} shows the spin textures across these phases,
at $\lambda_R=3~\mathrm{meV}$ and one value of $\lambda_I$ in each
phase. With increasing $\lambda_I$, bands 1 and 4 become nearly fully
polarized: the mBZ averages of $\langle s_z\rangle$ change from $-0.92$
and $0.84$ at $\lambda_I=1.2~\mathrm{meV}$ to $-0.996$ and $0.993$ at
$8.5~\mathrm{meV}$, and the largest in-plane spin of band 1, at
$0.16\,k_\theta$ from $\bar\Gamma$, decreases from $0.82$ to $0.19$.
The regions in which bands 2 and 3 exchange their spin character
(Fig.~\ref{fig:spin}) grow instead. At $\lambda_I=1.2$ and
$1.7~\mathrm{meV}$ they are three small spots $0.33\,k_\theta$ from
$\bar\Gamma$, covering less than 0.5\% of the mBZ. At
$4.0~\mathrm{meV}$ they are three $C_{3z}$-related pockets inside the
mBZ covering 8\%. At $6.0~\mathrm{meV}$ they have merged through the
$\bar K$ corners into a single region covering 36\%, and at
$8.5~\mathrm{meV}$ they cover 62\%: band 2 is then mostly spin down and
band 3 mostly spin up, and the original polarization survives only in a
triangle around $\bar\Gamma$ and around the $\bar K'$ corners.

The transitions of Eq.~(\ref{eq:SOC_chern_sequence}) take place at the
edges of these regions. At each transition, the out-of-plane spins of
bands 2 and 3 at the momenta where their gap closes change sign, so that
the reversed region spreads over these momenta.
The transitions $P_8\to P_7$ and $P_7\to P_5$ occur at three
$C_{3z}$-related momenta $0.31$ and $0.34\,k_\theta$ from $\bar\Gamma$,
where the gap is $9$ and $0.6~\mu$eV at $\lambda_I=1.4$ and
$2.5~\mathrm{meV}$, respectively. The first lies at the spots of $P_8$,
at the same distance from $\bar\Gamma$ as the $P_7\to P_8$ transition
driven by $V$ (Sec.~\ref{sec:thetaV}). At the transition from $P_5$ to
$(2,-3,2,-3)$, between $\lambda_I=5.4$ and $5.5~\mathrm{meV}$, the
gap closes at $\bar K$, where the three pockets merge, and $C_2$ and
$C_3$ change by one. The last transition occurs at three
$C_{3z}$-related momenta $0.74\,k_\theta$ from $\bar\Gamma$, near the
$\bar\Gamma$--$\bar M$ lines and on the boundary of the reversed
region, where the gap is $4~\mu$eV at $\lambda_I=7.3$ and
$7.4~\mathrm{meV}$. Close to this transition, the non-reversed region
of band 2 splits into the triangle around $\bar\Gamma$ and the regions
around $\bar K'$.

\subsection{Band structures, density of states, and van Hove singularities}
\label{sec:bands}

\begin{figure*}[!tbp]
  \centering
  \includegraphics[width=\textwidth]{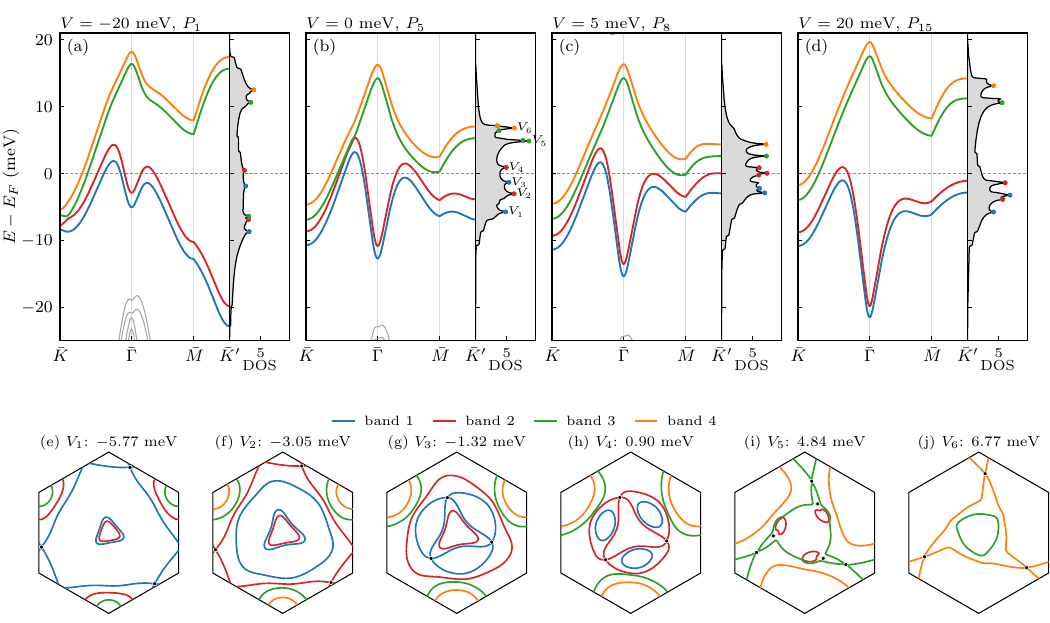}
  \caption{Band structures, density of states, and van Hove singularities at
  \(\theta=1.20^\circ\) with \(\lambda_I=\lambda_R=3~\mathrm{meV}\). (a)--(d) Bands of the
  \(K\) valley along the high-symmetry path (left) and DOS of the four low-energy bands,
  including both valleys, in \(\mathrm{eV}^{-1}\,\mathrm{nm}^{-2}\) (right), for
  (a) \(V=-20~\mathrm{meV}\) (\(P_1\)), (b) \(V=0\) (\(P_5\)), (c) \(V=5~\mathrm{meV}\)
  (\(P_8\)), and (d) \(V=20~\mathrm{meV}\) (\(P_{15}\)). Bands 1--4 are colored and the
  remote bands gray; energies are measured from the charge-neutrality energy \(E_F\).
  Dots on the DOS mark the vHS energies, colored by band, and the six DOS peaks at
  \(V=0\) are labeled \(V_1\)--\(V_6\). The path runs through the mBZ corners
  \(\bar K\) and \(\bar K'\), the Dirac points of the rotated monolayer and of the
  Bernal bilayer, respectively. (e)--(j) Constant-energy contours of bands 1--4 at
  \(V=0\) at the energies of \(V_1\)--\(V_6\), in the mBZ centered at \(\bar\Gamma\)
  (upper-right corner \(\bar K\), lower-right corner \(\bar K'\)); dots mark the saddle
  points that produce the peak. In (i) the contour is drawn at the energy of the lower
  of the two band-3 groups behind \(V_5\) (\(4.84\)~meV), and the dots show both groups
  (\(4.84\) and \(4.92\)~meV).}
  \label{fig:bands}
\end{figure*}

Figures~\ref{fig:bands}(a)--\ref{fig:bands}(d) show the band structure along the cut at
$\theta=1.20^{\circ}$ of Fig.~\ref{fig:phase}, $0.06^{\circ}$ above the
chiral magic angle $\theta^*\simeq1.14^{\circ}$ of the model
(Appendix~\ref{app:magic}), for four displacement fields, together with the DOS
discussed below. The bands of the $K'$ valley follow from
$E^{\tau}_n(\vk)=E^{-\tau}_n(-\vk)$. Over the whole mBZ, the four low-energy
bands are separated from the remote valence bands by a direct gap of at least
$10.2$~meV at $V=0$ ($13.7$ and $5.6$~meV at $V=-20$ and $20$~meV) and from
the remote conduction bands by at least $7.2$~meV ($8.8$ and $3.7$~meV)
[Fig.~\ref{fig:remote}]. The two central bands overlap in energy by $7.0$ to
$13.8$~meV along the whole cut, so the system is a compensated semimetal at
charge neutrality.

The spectrum is strongly electron--hole asymmetric. At $V=0$
[Fig.~\ref{fig:bands}(b)], the lower pair of low-energy bands spans
$-12.7$ to $6.0$~meV, with its minimum at $\bar\Gamma$ and its maximum
$0.3\,k_\theta$ from $\bar\Gamma$. The upper pair spans $-6.9$ to $16.3$~meV,
with its minimum at $\bar K$ and its maximum at $\bar\Gamma$. The asymmetry
comes from the inequivalence of the monolayer and Bernal-bilayer sectors
together with the $\gamma_4$ and $\Delta$ terms of the bilayer.

The displacement field reconstructs the low-energy bands substantially. Because it
acts with opposite signs on the two outer layers, it shifts the monolayer-derived
and bilayer-derived states in opposite directions. The total width of the
low-energy manifold is smallest, $26.9$~meV, at $V=-4.5$~meV, is $29.0$~meV at
$V=0$, and grows to $41.0$ and $41.2$~meV at $V=-20$ and $20$~meV. At
$V=-20$~meV the minimum of band 1 moves from $\bar\Gamma$ to $\bar K'$, where the
bilayer-like states follow the layer-3 potential [Fig.~\ref{fig:bands}(a)]; at
$V=20$~meV the minimum at $\bar\Gamma$ deepens to $-21.5$~meV
[Fig.~\ref{fig:bands}(d)].

The density of states (DOS) and van Hove singularities (vHSs)
characterize the low-energy electronic structure and provide useful
information about possible interaction-driven instabilities. A vHS
originates from a saddle point of the band dispersion, at which the
energy is locally maximal along one momentum direction and minimal
along another. In twisted AAB trilayer graphene, moir\'e tunneling and
hybridization between the monolayer- and bilayer-derived states
reconstruct the low-energy bands and generate multiple saddle points
in the moir\'e Brillouin zone (mBZ). These saddle points produce
pronounced peaks in the DOS. When such peaks lie close to the Fermi
energy, the enhanced DOS can amplify electronic interactions and favor
ordered phases such as superconductivity, magnetism, and density-wave
states.
We calculate the DOS per unit area as
\begin{equation}
\rho(E)
=
g_v
\sum_{n=1}^{4}
\int_{\mathrm{mBZ}}\frac{d^2\mathbf{k}}{(2\pi)^2}\,
\delta\!\left(E-\varepsilon_{n\mathbf{k}}\right),
\label{eq:DOS}
\end{equation}
where the sum is restricted to the four low-energy moir\'e bands and
$g_v=2$ accounts for the two time-reversal-related valleys. The
spin degree of freedom is already included explicitly in the four
SOC-split low-energy bands and therefore does not introduce an
additional degeneracy factor. The mBZ has the area
$(2\pi)^2/\mathcal{A}_M$, where the area of one real-space moir\'e unit
cell is
\begin{equation}
\mathcal{A}_M
=
\frac{\sqrt{3}}{2}a_M^2,
\label{eq:moire_area}
\end{equation}
where
\begin{equation}
a_M
=
\frac{a}{2\sin(\theta/2)}
=
\frac{\sqrt{3}a_0}{2\sin(\theta/2)}.
\label{eq:moire_period}
\end{equation}

\begin{figure}[!htbp]
  \centering
  \includegraphics[width=\columnwidth]{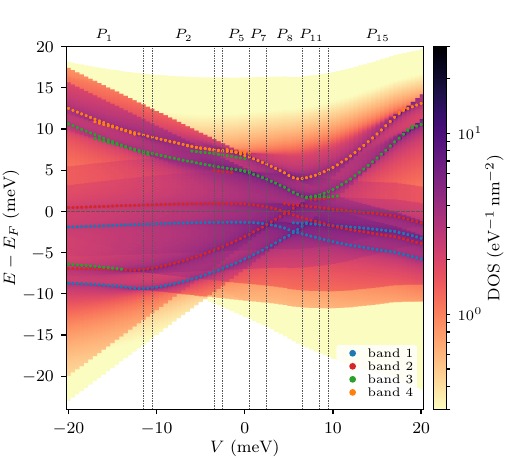}
  \caption{Density of states of the four low-energy moir\'e bands (both
  valleys) along the cut at \(\theta=1.20^\circ\) of Fig.~\ref{fig:phase},
  as a function of the displacement-field potential \(V\) and the energy
  measured from \(E_F\), with \(\lambda_I=\lambda_R=3~\mathrm{meV}\), on
  a logarithmic color scale. Points mark the energies of the saddle points
  of bands 1--4, i.e., of the vHSs; the three \(C_{3z}\)-related saddle
  points of each group coincide. Dotted lines mark the phase boundaries
  along the cut, labeled at the top by the phases of
  Eq.~(\ref{eq:voltage_phase_sequence}) that extend over more than one
  grid point of Fig.~\ref{fig:phase}.}
  \label{fig:dos_vscan}
\end{figure}

We evaluate the momentum integral by integrating the bands exactly after
linear interpolation on the two triangles of each cell of a $90\times90$
grid of the mBZ. For the DOS curves of Fig.~\ref{fig:bands} we then replace
the Dirac delta function by a Lorentzian,
\begin{equation}
\delta(E-\varepsilon_{n\mathbf{k}})
\longrightarrow
\frac{1}{\pi}
\frac{\eta}
{\left(E-\varepsilon_{n\mathbf{k}}\right)^2+\eta^2},
\label{eq:lorentzian}
\end{equation}
with $\eta=0.05$~meV; the map of Fig.~\ref{fig:dos_vscan} is not
broadened. We locate the vHSs directly as the saddle points of each band.
Every saddle point is converged by Newton iteration on the full
Hamiltonian with its exact derivatives, so the energies do not depend on
the broadening or on the grid. The
iterations start from candidates on the grid (discrete saddle points,
grid triangles around which the discretized gradient winds, and local
minima of $|\nabla_{\mathbf{k}}\varepsilon_{n\mathbf{k}}|$), from points
around $\bar\Gamma$, $\bar K$, and $\bar K'$, and from the critical
points found at neighboring $V$, and every saddle point is completed by
its two $C_{3z}$ partners. We also locate the extrema and find, at every
$V$ and for each band, as many saddle points as extrema, as the
Poincar\'e--Hopf theorem requires for a smooth function on the torus.
This balance is a consistency check rather than a proof of completeness,
since a missed pair of a saddle point and an extremum would leave it
intact.
The band energies are measured relative to the charge-neutrality
energy $E_F$. Numerically, $E_F$ is determined by half filling of the
four-band low-energy manifold,
\begin{equation}
E_F
=
\frac{1}{2}
\left(
E_{N_{\mathrm{st}}/2}
+
E_{N_{\mathrm{st}}/2+1}
\right),
\label{eq:neutrality_energy}
\end{equation}
where all eigenvalues of the four active bands over the sampled mBZ
are arranged in ascending order and $N_{\mathrm{st}}=4N_k$, with $N_k$
the number of grid points in the mBZ.

Figure~\ref{fig:bands}(b) shows the DOS at $V=0$, and
Figs.~\ref{fig:bands}(e)--\ref{fig:bands}(j) show the corresponding
constant-energy contours. In the absence of SOC (not shown), the DOS
exhibits three dominant peaks, at $-4.3$, $0.0$, and $6.0$~meV. When Ising and
Rashba SOCs with $\lambda_I=\lambda_R=3~\mathrm{meV}$ are included,
the spin degeneracy is lifted and the low-energy spectrum is
reconstructed into six resolved DOS peaks, labeled $V_1$--$V_6$.
This comparison demonstrates that proximity-induced SOC substantially
enriches the low-energy van Hove structure of twisted AAB trilayer graphene.

The constant-energy contours corresponding to $V_1$--$V_6$ reveal a
sequence of Lifshitz transitions. As the energy increases, the pockets
expand, merge, reconnect, and eventually disappear across the mBZ.
Because the threefold rotational symmetry $C_{3z}$ remains preserved,
the saddle points associated with the DOS peaks appear in groups of
three symmetry-related momenta. $V_1$ and $V_3$ come from band 1, $V_2$
and $V_4$ from band 2, $V_5$ from band 3, and $V_6$ from band 4. The
pronounced $V_5$ peak receives contributions from two groups of nearly
degenerate saddle points of band 3, at $4.84$ and $4.92$~meV,
corresponding to six saddle points in total. Their combined
contribution produces a comparatively strong enhancement of the DOS.
Three further groups give no resolved peak. Two groups of band 4, at
$7.12$~meV and only $8~\mu$eV apart, lie next to a band extremum and give
only a weak feature above $V_6$ that the broadening removes, and a group
of band 3 at $6.39$~meV lies $2.5~\mu$eV below a maximum of the same
band, $0.01\,k_\theta$ away. In total there are 30 saddle points at
$V=0$.

Figure~\ref{fig:dos_vscan} follows the DOS and the vHS energies along
the whole cut at $\theta=1.20^\circ$, in steps of $0.5$~meV in $V$. The
number of saddle points varies between 18 and 30, always in
$C_{3z}$-related groups of three, as groups appear or disappear together
with band extrema. The vHS energies evolve continuously with $V$. The
strong $V_5$ peak is specific to small $|V|$: its two groups of band-3
saddle points coexist only for $-0.91\lesssim V\lesssim0.79$~meV (among
the sampled voltages, at $V=-0.5$, $0$, and $0.5$~meV); beyond these
limits one of the groups has merged with a group of band-3 maxima. At
$V=-20$~meV, seven
groups at distinct energies produce seven resolved DOS peaks
[Fig.~\ref{fig:bands}(a)]. Three groups of band-2 saddle points
cross the charge-neutrality energy along the cut. Near
$V=5$~meV, in $P_8$ [Fig.~\ref{fig:bands}(c)], two of them pass through $E_F$: one
$0.48\,k_\theta$ from $\bar\Gamma$ at $V\approx4.4$~meV and one within
$0.06\,k_\theta$ of $\bar K'$ at $V\approx5.0$~meV. The latter group
approaches $\bar K'$ further with increasing $V$ ($0.014\,k_\theta$ at
$V=5.5$~meV), near the $P_8\to P_{11}$ transition at which the gap
between bands 2 and 3 closes at $\bar K'$. The third group,
$0.64\,k_\theta$ from $\bar\Gamma$, crosses $E_F$ at $V\approx12.5$~meV,
in $P_{15}$. The vHSs
of bands 3 and 4 come closest to $E_F$ near $V=6$--$7$~meV, at $1.6$
and $4.0$~meV above it.

These results demonstrate that SOC lifts the spin degeneracy and
reconstructs the low-energy band dispersion, thereby enriching van Hove
singularity structures. The perpendicular displacement field moves the
groups of saddle points in energy and momentum, changes their number,
and tunes vHSs of band 2 through the charge-neutrality energy, while
preserving the underlying $C_{3z}$ symmetry.

\section{Conclusion}
\label{sec:conclusion}

The electronic and topological properties of twisted AAB trilayer graphene originate from its intrinsically asymmetric monolayer--Bernal-bilayer structure. In the Bernal bilayer, the skew interlayer hopping \(\gamma_3\) produces trigonal warping and generates three \(C_{3z}\)-related satellite Dirac points, whereas \(\gamma_4\) and the dimer-site energy offset \(\Delta\) contribute to electron--hole asymmetry. The breaking of \(C_{2z}T\) symmetry permits nonzero Chern numbers in an individual valley. In the five extended phases that dominate the phase diagram for \(\theta\geq1.05^\circ\), the four low-energy bands carry a total Chern number \(C_{\mathrm{tot}}=-2\) in the \(K\) valley and \(C_{\mathrm{tot}}=+2\) in the time-reversed \(K'\) valley. Variations in the twist angle, displacement-field potential, and SOC strengths can redistribute the Chern numbers among the individual bands. Their total Chern number remains invariant along any continuous parameter path on which the four bands remain separated from the remote bands by direct gaps throughout the moir\'e Brillouin zone. For \(\theta\geq1.11^\circ\), \(C_{\mathrm{tot}}=-2\) throughout the phase diagram. At \(\theta=1.10^\circ\), band crossings and exchanges with the remote dispersive bands change the Chern-number sum of the four low-energy bands in two intervals of the displacement field. Below \(1.10^\circ\), where the four-band manifold approaches the remote bands, these exchanges become generic: for \(1.04^\circ\leq\theta\leq1.08^\circ\) the sum deviates from \(-2\) at every sampled displacement field, and between \(0.80^\circ\) and \(1.03^\circ\) it ranges, on the grid, from \(-8\) to \(0\), with \(C_{\mathrm{tot}}=-2\) restored mainly at large positive displacement fields and at three points with \(V\leq-19\)~meV; between grid points, two closings in quick succession can produce narrow intervals with other totals, including \(C_{\mathrm{tot}}=-2\). Regions that are separated from each other by such closings can carry different totals even where the four bands are isolated from the remote bands, for example \(C_{\mathrm{tot}}=-4\) at \(\theta=1.03^\circ\) and \(V=-20\)~meV. The predominant transfers of one and three units of Chern number between bands are consistent with gap closings at a single Dirac point and at three \(C_{3z}\)-related Dirac points, respectively.

The threefold rotational symmetry is also reflected in the momentum-space spin textures and van Hove singularities. The Ising SOC makes bands 1 and 3 mostly spin down and bands 2 and 4 mostly spin up, and the Rashba SOC adds an in-plane spin that winds around \(\bar\Gamma\). Bands 2 and 3 exchange their spin character in small regions of the mBZ, which the displacement field moves from the \(\bar K\) corners through three \(C_{3z}\)-related interior regions to the \(\bar K'\) corners. Along \(\theta=1.20^\circ\), the Chern number is transferred between these two bands at these regions: by three at three \(C_{3z}\)-related momenta and by one at \(\bar K\) or \(\bar K'\). The twist angle mainly modifies the positions and orientations of the regions. At \(V=0\), the band topology is controlled by the Ising SOC, whereas the Rashba SOC shifts the phase boundaries by at most \(0.5~\mathrm{meV}\) for \(1\le\lambda_R\le10~\mathrm{meV}\). Increasing \(\lambda_I\) polarizes bands 1 and 4 almost completely and enlarges the regions in which bands 2 and 3 exchange their spin character: three small spots become three pockets, which merge through the \(\bar K\) corners and finally cover most of the mBZ. Each \(\lambda_I\)-driven transition takes place at the edge of these regions, and the only transfer of one unit of Chern number occurs at \(\bar K\), where the three pockets merge.

In the absence of SOC, the DOS contains three dominant peaks. Proximity-induced SOC lifts the spin degeneracy and produces six resolved peaks at zero displacement field. 
Each peak is associated with one group of three \(C_{3z}\)-related saddle points, except the strongest, which receives contributions from two nearly degenerate groups that coexist only for \(-0.91\lesssim V\lesssim0.79\) meV. Along \(\theta=1.20^\circ\), the displacement field moves the groups of saddle points in energy and momentum and changes their number between six and ten; at \(V=-20\) meV seven groups produce seven resolved DOS peaks. Three groups of band-2 vHSs cross the charge-neutrality energy, two near \(V=5\) meV, in \(P_8\), and one near \(V=12.5\) meV, in \(P_{15}\). The accompanying reconnections of constant-energy contours indicate a sequence of Lifshitz transitions.

Taken together, these results demonstrate how the asymmetric layer structure, trigonal warping, proximity-induced SOC, and perpendicular displacement field jointly control the van Hove singularities, valley-dependent band topology, and momentum-space spin textures of twisted AAB trilayer graphene, while preserving the underlying \(C_{3z}\) symmetry.
\section*{Acknowledgement}
\noindent
This work is financially supported by the National Key R\&D Program of China (No. 2022YFA1403100, 2022YFA1403101) and the National Natural Science Foundation of China (No. 22372096). 

\noindent
Y.M.\ acknowledges support from the Horizon Europe research and innovation programme under European Innovation Council (EIC) Pathfinder Grant Agreement No.\ 101306664 (AIM). Funded by the European Union. Views and opinions expressed are however those of the author(s) only and do not necessarily reflect those of the European Union or the European Innovation Council and SMEs Executive Agency (EISMEA). Neither the European Union nor the granting authority can be held responsible for them.
\appendix
\section{Explicit matrix form}
\label{app:matrix}

In the layer basis $(1,2,3)$, the Hamiltonian~(\ref{eq:Htot}) reads
\begin{widetext}
\begin{equation}
  H^{\tau} =
  \begin{pmatrix}
    h^{\tau}(\hk) - V + h^{\tau}_{\soc} & T^{\tau\dagger}(\rvec) & 0\\[4pt]
    T^{\tau}(\rvec) & h^{\tau}(\hk) + \Delta\,\Pi_B & g^{\tau\dagger}(\hk)\\[4pt]
    0 & g^{\tau}(\hk) & h^{\tau}(\hk) + V + \Delta\,\Pi_A + h^{\tau}_{\soc}
  \end{pmatrix},
  \label{eq:Hmatrix}
\end{equation}
\end{widetext}
where each entry is a $4\times4$ matrix in sublattice $\otimes$ spin space and the
spin-independent entries are multiplied by $s_0$.

The Hamiltonian~(\ref{eq:Htot}) conserves crystal momentum $\vk$ in the mBZ. We
expand the monolayer states in plane waves $|1,\mathbf{p}\rangle$ with
$\mathbf{p}=\vk+\vG$, and the bilayer states in $|l,\mathbf{p}'\rangle$ ($l=2,3$) with
$\mathbf{p}'=\vk+\vG-\tau\mathbf{q}_0$, where $\vG=m\vb_1+n\vb_2$. The nonzero matrix
elements are
\begin{subequations}
\label{eq:pw}
\begin{align}
  \langle 1,\mathbf{p}|H^{\tau}|1,\mathbf{p}\rangle
    &= h^{\tau}(\mathbf{p}) - V + h^{\tau}_{\soc},\\
  \langle 2,\mathbf{p}'|H^{\tau}|2,\mathbf{p}'\rangle
    &= h^{\tau}(\mathbf{p}') + \Delta\,\Pi_B,\\
  \langle 3,\mathbf{p}'|H^{\tau}|3,\mathbf{p}'\rangle
    &= h^{\tau}(\mathbf{p}') + V + \Delta\,\Pi_A + h^{\tau}_{\soc},\\
  \langle 3,\mathbf{p}'|H^{\tau}|2,\mathbf{p}'\rangle
    &= g^{\tau}(\mathbf{p}'),\\
  \langle 2,\mathbf{p}-\tau\mathbf{q}_j|H^{\tau}|1,\mathbf{p}\rangle
    &= t^{\tau}_{j}\quad (j=0,1,2),
\end{align}
\end{subequations}
together with their Hermitian conjugates. Since $\mathbf{q}_j-\mathbf{q}_0$ is a
reciprocal-lattice vector, the tunneling maps the monolayer lattice onto the bilayer
lattice.

With this choice of plane waves, the monolayer Dirac point lies at $\vk=0$ and the
bilayer Dirac point at $\vk=\tau\mathbf{q}_0$, while the mBZ center lies at
\begin{equation}
  \bar\Gamma = -\tau k_\theta\left(\tfrac{\sqrt3}{2},\tfrac12\right).
  \label{eq:Gamma}
\end{equation}
The other high-symmetry points used in this work are
$\bar K=\bar\Gamma+k_\theta(\tfrac{\sqrt3}{2},\tfrac12)$,
$\bar M=\bar\Gamma+k_\theta(\tfrac{\sqrt3}{2},0)$, and
$\bar K'=\bar\Gamma+k_\theta(\tfrac{\sqrt3}{2},-\tfrac12)$. For $\tau=+$, $\bar K$ and
$\bar K'$ are the monolayer and bilayer Dirac points, respectively. For $\tau=-$ the
roles are exchanged ($\bar K\equiv\tau\mathbf{q}_0$ and $\bar K'\equiv0$ up to
reciprocal-lattice vectors), consistent with $E^{\tau}_n(\vk)=E^{-\tau}_n(-\vk)$.

A useful check of the model and of its plane-wave implementation is the bilayer
Dirac point $\bar K'$ for $\tau=+$. There, the non-dimer orbital $B_3$ of the
bilayer plane wave with $\mathbf{p}'=0$ couples to nothing except the layer-3 SOC:
$g^{\tau}(0)$ contains only $\gamma_1$, which acts on the dimer sites, and
$T^{\tau}$ does not reach layer~3. The spectrum therefore contains a level at
$E\simeq V\pm\lambda_I/2$ on the energy scale of Eq.~(\ref{eq:Htot}). At
$\theta=1.20^\circ$ we find $-1.50$ and $+1.51$~meV for $V=0$, and $-21.50$ and
$-18.48$~meV for $V=-20$~meV, within $0.02$~meV of $V\pm1.5$~meV for all four
displacement fields of Fig.~\ref{fig:bands}; the residual deviation comes from
Rashba-induced mixing with the dimer site $A_3$.

For $\theta\ge1.05^\circ$ we keep all $\vG$ with $|\vG|\le3|\vb_1|$ (37
vectors, a $444\times444$ matrix per valley). Since $|\vb_1|$ decreases
with $\theta$, more plane waves are needed at smaller angles. For
$\theta<1.05^\circ$, which enters only the phase diagram of
Fig.~\ref{fig:phase}, we keep $|\vG|\le4|\vb_1|$ (61 vectors, a
$732\times732$ matrix). The convergence of the band energies with the
cutoff, and the rechecks with larger cutoffs of points with very small
gaps, are given in Appendix~\ref{app:wilson}.

\section{Flat bands and the magic angle}
\label{app:magic}

In twisted bilayer graphene the magic angle is sharply defined in the chiral limit
$w_0=0$. There the two central bands of each valley and spin become exactly flat
when $\alpha\equiv w_1/(\hbar v_F k_\theta)$ equals $\alpha^*\simeq0.586$, the
first chiral magic value~\cite{Tarnopolsky2019}. The same definition applies to
twisted AAB trilayer graphene once the terms that break the sublattice chiral
symmetry are removed. We set $w_0=0$, drop the Bernal-bilayer terms
$\gamma_3=\gamma_4=0$ and $\Delta=0$, keep only the dimer hopping $\gamma_1$, and set
$V=0$. Without SOC every remaining term of Eq.~(\ref{eq:Htot}) connects opposite
sublattices, so the Hamiltonian anticommutes with $\sigma_z$. In this limit, chiral
twisted monolayer--multilayer graphene has exactly flat bands at the magic angles
of twisted bilayer graphene~\cite{Ledwith2022}. With
$k_\theta=(8\pi/3a)\sin(\theta/2)$ and the parameters of Table~\ref{tab:param}, the
condition $\alpha=\alpha^*$ gives
\begin{equation}
  \theta^* = 2\arcsin\!\left(\frac{3a\,w_1}{8\pi\,\alpha^*\,\hbar v_F}\right)
  \simeq 1.136^{\circ}.
  \label{eq:magic}
\end{equation}
The calculations in this appendix keep all $\vG$ with $|\vG|\le4|\vb_1|$ and
sample the mBZ on a $12\times12$ grid.

\begin{figure}[!htbp]
  \centering
  \includegraphics[width=\columnwidth]{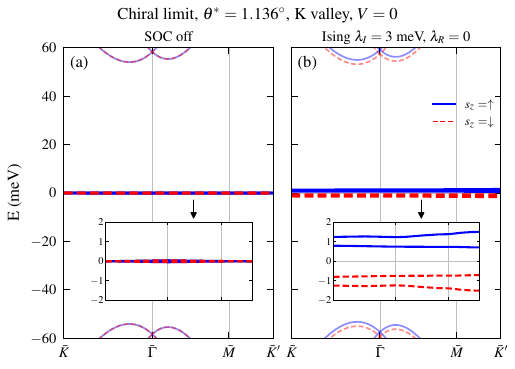}
  \caption{Bands of twisted AAB trilayer graphene in the chiral limit
  ($w_0=\gamma_3=\gamma_4=\Delta=0$, $V=0$) at the magic angle
  $\theta^*=1.136^{\circ}$, $K$ valley. (a) Without SOC; the bands are spin
  degenerate. (b) Ising SOC $\lambda_I=3$~meV with $\lambda_R=0$. Solid blue and
  dashed red lines are $s_z=\uparrow$ and $\downarrow$; the four flat bands are
  drawn with thicker lines. Insets: the flat bands on a $\pm2$~meV scale.}
  \label{fig:chiral}
\end{figure}

Without SOC [Fig.~\ref{fig:chiral}(a)], the four low-energy bands (two per spin)
lie within $0.05$~meV of $E=0$ over the whole mBZ. They are separated from the
remote bands by $54$~meV. The residual width reflects the finite precision of
$\alpha^*$. Detuning the twist angle by $\pm0.005^{\circ}$ increases the width to
$0.3$--$0.4$~meV, by $\pm0.01^{\circ}$ to $0.7$--$0.8$~meV, and by $\pm0.04^{\circ}$
to $3$~meV.

The Ising term $\tau s_z\lambda_I/2$ is sublattice independent and therefore breaks
the chiral symmetry. For $\lambda_R=0$ it conserves $s_z$, so the two spin sectors
decouple. Within each spin sector it acts as the layer potential
$\tau s\,(\lambda_I/2)L_z^2$ with $s=\pm1$. To first order, it shifts the flat bands
by $\tau s\,\lambda_I/2$ times the eigenvalues of $L_z^2$ projected onto the
flat-band subspace, which measure the weight of the flat-band states on the
outer layers. In the $K$ valley [Fig.~\ref{fig:chiral}(b)], the spin-$\uparrow$
flat bands lie at $0.71$--$0.79$ and $1.23$--$1.50$~meV, and the spin-$\downarrow$
bands at the opposite energies. At $\bar K'$ the wider band of each spin reaches
$\pm\lambda_I/2$, its maximum for spin $\uparrow$ and its minimum for spin $\downarrow$;
this is the $B_3$ level discussed in Appendix~\ref{app:matrix}. The bands remain
nearly flat, with widths of $0.09$ and $0.27$~meV at $\theta^*$. Within the
$0.005^{\circ}$ resolution of our scan, the narrower band of each spin is narrowest
at $\theta^*$: its width rises to $0.22$--$0.29$~meV at $\theta^*\pm0.005^{\circ}$.
The width of the wider band changes only between $0.26$ and $0.28$~meV over this
range, with a maximum rather than a minimum near $\theta^*$. The narrower band thus defines a
spin-resolved magic angle for $\lambda_R=0$; it is the same for both spins and
equals $\theta^*$ within $0.005^{\circ}$. Time reversal
maps these results onto the $K'$ valley with the spins exchanged. The Rashba term
mixes the two spin sectors, so a magic angle for each spin is no longer defined.
For $\lambda_I=\lambda_R=3$~meV the four widths at $\theta^*$ are $0.09$--$0.40$~meV,
and within the same resolution the largest of them is smallest at $\theta^*$.

With the full parameter set of Table~\ref{tab:param}, the chiral symmetry is
broken by $w_0$, $\gamma_3$, $\gamma_4$, and $\Delta$, and the low-energy bands are
not flat at any twist angle. For $V=0$ and $\lambda_I=\lambda_R=3$~meV, we sampled
the mBZ on a $24\times24$ grid. The widths of the two lower bands remain between
$15$ and $17$~meV for $1.00^{\circ}\le\theta\le1.20^{\circ}$, with a shallow
minimum near $1.12^{\circ}$. The widths of the two upper bands increase
monotonically, from $14$~meV at $1.00^{\circ}$ to $21$~meV at $1.20^{\circ}$ and
$27$~meV at $1.30^{\circ}$. The lower and upper pairs overlap in energy by
$11$--$13$~meV. A minimum-bandwidth criterion therefore identifies only a broad
range of twist angles rather than a sharp magic angle. We use $\theta^*$ of
Eq.~(\ref{eq:magic}) as the reference magic angle of the model. The twist angle
$\theta=1.20^{\circ}$ of the cut studied in Sec.~\ref{sec:results} lies
$0.06^{\circ}$ above it.

\section{Adaptive Wilson-loop calculation of the Chern numbers}
\label{app:wilson}

The Chern numbers of Fig.~\ref{fig:phase} (2091 points) are computed
with the plane-wave cutoffs of Appendix~\ref{app:matrix}. The reciprocal
cell of Eq.~(\ref{eq:wilson}) is centered midway between the two layer
Dirac points, $\mathbf{k}_0=-\tfrac23(\mathbf{b}_1+\mathbf{b}_2)$. In
this cell and for $|V|\le20$~meV, the energies of the four bands and of
the adjacent remote bands obtained with $|\mathbf{G}|\le3|\mathbf{b}_1|$
differ from those obtained with $|\mathbf{G}|\le7|\mathbf{b}_1|$ by up
to $3.5~\mu$eV at $\theta=1.30^\circ$, $11~\mu$eV at $1.05^\circ$, and
$91~\mu$eV at $0.80^\circ$; for the four bands alone, the error is
$1~\mu$eV at $\theta=1.20^\circ$ and $V=0$ and up to $7~\mu$eV for
$1.05^\circ\le\theta\le1.30^\circ$. With $|\mathbf{G}|\le4|\mathbf{b}_1|$
the error is up to $0.03~\mu$eV at $1.05^\circ$ and $0.74~\mu$eV at
$0.80^\circ$, and with $|\mathbf{G}|\le5|\mathbf{b}_1|$ about
$2$~neV. With this choice of cell, the truncated plane-wave basis
reproduces the energies of the four bands at $\mathbf{k}$ and
$\mathbf{k}+\mathbf{b}_{1,2}$ to $1~\mu$eV at $\theta=1.20^\circ$ and
$V=0$ and to within $7~\mu$eV over the whole phase diagram; for
$\mathbf{k}_0=0$ the error reaches $0.6$ and $1.4$~meV, respectively.

The refinement of Sec.~\ref{sec:chern} starts from $45$ loops with
$45$ points each. A loop segment $[t,t']$ is bisected while $|\det O_{\mathcal{S}}(t,t')|<1-\epsilon$
for any band set or while the smallest direct gap at an end point is
below $\Delta_{\min}$. A loop is inserted midway between two neighbors
while the change of $\operatorname{Arg}\det W_{\mathcal{S}}$, or the
circular Hausdorff distance between the Wannier spectra, exceeds
$\delta$. The first settings are $\epsilon=0.05$,
$\Delta_{\min}=0.05$~meV, $\delta=0.5$~rad, with at most 8 bisections
in each direction.

Besides (i) the additivity of the windings and (ii) the $C_{3z}$ check
of Sec.~\ref{sec:chern}, a point is accepted only if (iii) every step of
$\operatorname{Arg}\det W_{\mathcal{S}}$ between neighboring loops is at
most $\delta$ and (iv) no segment at the finest resolution has
$|\langle u_{n\mathbf{k}(s,t)}|u_{n\mathbf{k}(s,t')}\rangle|<1-\epsilon$
for any of the four bands. A point that fails is recomputed with stricter
settings: a $90\times90$ start with $\epsilon=0.025$,
$\Delta_{\min}=0.025$~meV, $\delta=0.35$~rad, and 10 bisections; then a
$135\times135$ start with $\epsilon=0.01$,
$\Delta_{\min}=0.01$~meV, and $\delta=0.2$~rad; and finally a $90\times90$ start with up to 20
bisections driven by the overlaps alone ($\Delta_{\min}=0$). With
$|\mathbf{G}|\le3|\mathbf{b}_1|$, 1061 points are accepted: 1028 with the
first settings, 26 with the second, and 7 with the last. At four points,
all settings give the same Chern numbers but fail condition (iv). At
these points a direct gap at $\bar\Gamma$ is only 2--4~$\mu$eV. In this cell
$\bar\Gamma$ is a corner, where the loops close through the plane-wave
shift, so the basis error mixes the two nearly degenerate bands in the
closing overlaps at any resolution. These four points, and one point
whose check with $|\mathbf{G}|\le4|\mathbf{b}_1|$ required the second
settings, are taken from calculations with
$|\mathbf{G}|\le4|\mathbf{b}_1|$. These pass all conditions with the
second settings and give the same Chern numbers as
$|\mathbf{G}|\le3|\mathbf{b}_1|$. For $\theta<1.05^\circ$, the
$135\times135$ settings, which never were the accepting settings for
$\theta\ge1.05^\circ$, were skipped. All 1025 points with
$|\mathbf{G}|\le4|\mathbf{b}_1|$ are accepted: 929 with the first
settings, 71 with the second, and 25 with the last.

Two further checks confirm the results. The points whose smallest
sampled direct gap involving the four bands, including the gaps to the
adjacent remote bands, is comparable to the basis error were recomputed
with a larger basis: 101 other points with $\theta\ge1.05^\circ$ and a
gap below $20~\mu$eV with $|\mathbf{G}|\le4|\mathbf{b}_1|$, and 31
points with $\theta<1.05^\circ$ and a gap below $2~\mu$eV with
$|\mathbf{G}|\le5|\mathbf{b}_1|$. The 1175 points adjacent to a phase
boundary were recomputed with the loops taken along $\mathbf{b}_1$
instead of $\mathbf{b}_2$, with a shifted cell origin, and with the same
basis. All of these calculations reproduce the Chern numbers of
Fig.~\ref{fig:phase}, with one exception. At $\theta=0.81^\circ$ and
$V=3$~meV the recomputation gives $C_4=1$ instead of $0$, also with
$|\mathbf{G}|\le5|\mathbf{b}_1|$, which violates the constraint
$C_4\equiv0\pmod 3$ imposed by the $C_{3z}$ eigenvalues. There, three
$C_{3z}$-related minima of the gap between band 4 and the upper remote
band, of about $1~\mu$eV, lie next to $\bar\Gamma$, close to a corner of
both cells. With the cell origin moved so that $\bar\Gamma$ lies well
inside the cell, and with $|\mathbf{G}|\le5|\mathbf{b}_1|$, the
calculation gives $C_4=0$, consistent with the $C_{3z}$ eigenvalues and
with Fig.~\ref{fig:phase}.

The SOC phase diagram of Fig.~\ref{fig:soc} (8281 points) is computed in
the same way with $|\mathbf{G}|\le3|\mathbf{b}_1|$, skipping the
$135\times135$ settings. All points are accepted: 8142 with the first
settings, 118 with the second, and 21 with the last. The 855 points
whose smallest sampled direct gap is below $20~\mu$eV were recomputed
with $|\mathbf{G}|\le4|\mathbf{b}_1|$, and the 736 points adjacent to a
phase boundary with the loops taken along $\mathbf{b}_1$ and a shifted
cell origin. All of these calculations reproduce the Chern numbers of
Fig.~\ref{fig:soc}.

\begin{figure}[!tbp]
  \centering
  \includegraphics[width=\columnwidth]{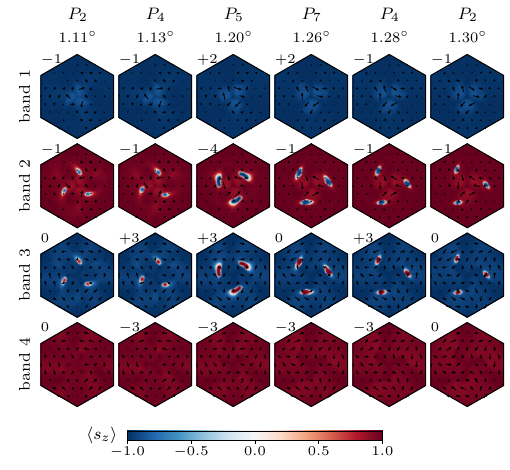}
  \caption{Momentum-resolved spin textures of the four low-energy moir\'e
  bands in the \(K\) valley for each phase interval along the cut at \(V=0\) of
  Fig.~\ref{fig:phase}(a) with \(\theta\ge1.10^\circ\), at
  \(\lambda_I=\lambda_R=3~\mathrm{meV}\). Columns: one twist angle,
  given at the top, in each phase interval, in increasing order. Rows,
  colors, arrows, and the Chern numbers \(C_n\) at the upper left of
  each panel as in Fig.~\ref{fig:spin}.}
  \label{fig:spin_twist}
\end{figure}

\section{Twist-angle dependence of the spin textures}
\label{app:spin}

Figure~\ref{fig:spin_twist} shows the spin textures along the cut at
$V=0$ of Fig.~\ref{fig:phase}(a). For $\theta\ge1.10^\circ$, where
$C_{\mathrm{tot}}=-2$, this cut passes through six phase intervals with
four distinct phases, $P_2$
($1.10$--$1.12^\circ$), $P_4$ ($1.13$--$1.14^\circ$), $P_5$
($1.15$--$1.25^\circ$), $P_7$ ($1.26^\circ$), $P_4$
($1.27$--$1.29^\circ$), and $P_2$ ($1.30^\circ$). The overall
polarization hardly changes with $\theta$: at all six angles the mBZ
averages of $\langle s_z\rangle$ of bands 1 and 4 are $-0.98$ and
$0.96$, both bands keep $|\langle s_z\rangle|\ge0.86$ over the whole
mBZ, and the largest in-plane spin of band 1 decreases only from $0.51$
to $0.48$. At all six angles, bands 2 and 3 contain three
$C_{3z}$-related elongated pockets of reversed spin, covering 1--3\% of
the mBZ, the most in $P_5$. As $\theta$ increases, the pockets move
away from $\bar\Gamma$, from $0.33$ to $0.45\,k_\theta$, and rotate
clockwise about $\bar\Gamma$ by about $80^\circ$: they lie near the
$\bar\Gamma$--$\bar K'$ lines at $1.11^\circ$, near the
$\bar\Gamma$--$\bar K$ lines at $1.20^\circ$, and near the
$\bar\Gamma$--$\bar M$ lines at $1.30^\circ$, and their long axes turn
with them. The twist angle thus mainly changes the positions and
orientations of these regions, whereas the Ising SOC changes their
extent and connectivity (Fig.~\ref{fig:spin_soc}) and the
displacement field moves them between the $\bar K$ and $\bar K'$
corners (Fig.~\ref{fig:spin}). Of the five transitions along this cut,
$P_2\to P_4$ and $P_4\to P_2$ transfer Chern number between bands 3
and 4, $P_4\to P_5$ between bands 1 and 2, and $P_5\to P_7$ between
bands 2 and 3, while $P_7\to P_4$ changes $C_1$ and $C_3$ by three
each and thus combines transfers between bands 1 and 2 and between
bands 2 and 3 within $0.01^\circ$.

\bibliography{refs}

\begin{thebibliography}{57}%
\makeatletter
\providecommand \@ifxundefined [1]{%
 \@ifx{#1\undefined}
}%
\providecommand \@ifnum [1]{%
 \ifnum #1\expandafter \@firstoftwo
 \else \expandafter \@secondoftwo
 \fi
}%
\providecommand \@ifx [1]{%
 \ifx #1\expandafter \@firstoftwo
 \else \expandafter \@secondoftwo
 \fi
}%
\providecommand \natexlab [1]{#1}%
\providecommand \enquote  [1]{``#1''}%
\providecommand \bibnamefont  [1]{#1}%
\providecommand \bibfnamefont [1]{#1}%
\providecommand \citenamefont [1]{#1}%
\providecommand \href@noop [0]{\@secondoftwo}%
\providecommand \href [0]{\begingroup \@sanitize@url \@href}%
\providecommand \@href[1]{\@@startlink{#1}\@@href}%
\providecommand \@@href[1]{\endgroup#1\@@endlink}%
\providecommand \@sanitize@url [0]{\catcode `\\12\catcode `\$12\catcode `\&12\catcode `\#12\catcode `\^12\catcode `\_12\catcode `\%12\relax}%
\providecommand \@@startlink[1]{}%
\providecommand \@@endlink[0]{}%
\providecommand \url  [0]{\begingroup\@sanitize@url \@url }%
\providecommand \@url [1]{\endgroup\@href {#1}{\urlprefix }}%
\providecommand \urlprefix  [0]{URL }%
\providecommand \Eprint [0]{\href }%
\providecommand \doibase [0]{https://doi.org/}%
\providecommand \selectlanguage [0]{\@gobble}%
\providecommand \bibinfo  [0]{\@secondoftwo}%
\providecommand \bibfield  [0]{\@secondoftwo}%
\providecommand \translation [1]{[#1]}%
\providecommand \BibitemOpen [0]{}%
\providecommand \bibitemStop [0]{}%
\providecommand \bibitemNoStop [0]{.\EOS\space}%
\providecommand \EOS [0]{\spacefactor3000\relax}%
\providecommand \BibitemShut  [1]{\csname bibitem#1\endcsname}%
\let\auto@bib@innerbib\@empty
\bibitem [{\citenamefont {Cao}\ \emph {et~al.}(2018{\natexlab{a}})\citenamefont {Cao}, \citenamefont {Fatemi}, \citenamefont {Demir}, \citenamefont {Fang}, \citenamefont {Tomarken}, \citenamefont {Luo}, \citenamefont {Sanchez-Yamagishi}, \citenamefont {Watanabe}, \citenamefont {Taniguchi}, \citenamefont {Kaxiras}, \citenamefont {Ashoori},\ and\ \citenamefont {Jarillo-Herrero}}]{Cao2018}%
  \BibitemOpen
  \bibfield  {author} {\bibinfo {author} {\bibfnamefont {Y.}~\bibnamefont {Cao}}, \bibinfo {author} {\bibfnamefont {V.}~\bibnamefont {Fatemi}}, \bibinfo {author} {\bibfnamefont {A.}~\bibnamefont {Demir}}, \bibinfo {author} {\bibfnamefont {S.}~\bibnamefont {Fang}}, \bibinfo {author} {\bibfnamefont {S.~L.}\ \bibnamefont {Tomarken}}, \bibinfo {author} {\bibfnamefont {J.~Y.}\ \bibnamefont {Luo}}, \bibinfo {author} {\bibfnamefont {J.~D.}\ \bibnamefont {Sanchez-Yamagishi}}, \bibinfo {author} {\bibfnamefont {K.}~\bibnamefont {Watanabe}}, \bibinfo {author} {\bibfnamefont {T.}~\bibnamefont {Taniguchi}}, \bibinfo {author} {\bibfnamefont {E.}~\bibnamefont {Kaxiras}}, \bibinfo {author} {\bibfnamefont {R.~C.}\ \bibnamefont {Ashoori}},\ and\ \bibinfo {author} {\bibfnamefont {P.}~\bibnamefont {Jarillo-Herrero}},\ }\bibfield  {title} {\bibinfo {title} {Correlated insulator behaviour at half-filling in magic-angle graphene superlattices},\ }\href {https://doi.org/10.1038/nature26154} {\bibfield  {journal} {\bibinfo  {journal} {Nature}\ }\textbf {\bibinfo {volume} {556}},\ \bibinfo {pages} {80} (\bibinfo {year} {2018}{\natexlab{a}})}\BibitemShut {NoStop}%
\bibitem [{\citenamefont {Cao}\ \emph {et~al.}(2018{\natexlab{b}})\citenamefont {Cao}, \citenamefont {Fatemi}, \citenamefont {Fang}, \citenamefont {Watanabe}, \citenamefont {Taniguchi}, \citenamefont {Kaxiras},\ and\ \citenamefont {Jarillo-Herrero}}]{Cao2018_2}%
  \BibitemOpen
  \bibfield  {author} {\bibinfo {author} {\bibfnamefont {Y.}~\bibnamefont {Cao}}, \bibinfo {author} {\bibfnamefont {V.}~\bibnamefont {Fatemi}}, \bibinfo {author} {\bibfnamefont {S.}~\bibnamefont {Fang}}, \bibinfo {author} {\bibfnamefont {K.}~\bibnamefont {Watanabe}}, \bibinfo {author} {\bibfnamefont {T.}~\bibnamefont {Taniguchi}}, \bibinfo {author} {\bibfnamefont {E.}~\bibnamefont {Kaxiras}},\ and\ \bibinfo {author} {\bibfnamefont {P.}~\bibnamefont {Jarillo-Herrero}},\ }\bibfield  {title} {\bibinfo {title} {Unconventional superconductivity in magic-angle graphene superlattices},\ }\href {https://doi.org/10.1038/nature26160} {\bibfield  {journal} {\bibinfo  {journal} {Nature}\ }\textbf {\bibinfo {volume} {556}},\ \bibinfo {pages} {43} (\bibinfo {year} {2018}{\natexlab{b}})}\BibitemShut {NoStop}%
\bibitem [{\citenamefont {Polshyn}\ \emph {et~al.}(2019)\citenamefont {Polshyn}, \citenamefont {Yankowitz}, \citenamefont {Chen}, \citenamefont {Zhang}, \citenamefont {Watanabe}, \citenamefont {Taniguchi}, \citenamefont {Dean},\ and\ \citenamefont {Young}}]{Polshyn2019}%
  \BibitemOpen
  \bibfield  {author} {\bibinfo {author} {\bibfnamefont {H.}~\bibnamefont {Polshyn}}, \bibinfo {author} {\bibfnamefont {M.}~\bibnamefont {Yankowitz}}, \bibinfo {author} {\bibfnamefont {S.}~\bibnamefont {Chen}}, \bibinfo {author} {\bibfnamefont {Y.}~\bibnamefont {Zhang}}, \bibinfo {author} {\bibfnamefont {K.}~\bibnamefont {Watanabe}}, \bibinfo {author} {\bibfnamefont {T.}~\bibnamefont {Taniguchi}}, \bibinfo {author} {\bibfnamefont {C.~R.}\ \bibnamefont {Dean}},\ and\ \bibinfo {author} {\bibfnamefont {A.~F.}\ \bibnamefont {Young}},\ }\bibfield  {title} {\bibinfo {title} {Large linear-in-temperature resistivity in twisted bilayer graphene},\ }\href {https://doi.org/10.1038/s41567-019-0596-3} {\bibfield  {journal} {\bibinfo  {journal} {Nat. Phys.}\ }\textbf {\bibinfo {volume} {15}},\ \bibinfo {pages} {1011} (\bibinfo {year} {2019})}\BibitemShut {NoStop}%
\bibitem [{\citenamefont {Sharpe}\ \emph {et~al.}(2019)\citenamefont {Sharpe}, \citenamefont {Fox}, \citenamefont {Barnard}, \citenamefont {Finney}, \citenamefont {Watanabe}, \citenamefont {Taniguchi}, \citenamefont {Kastner},\ and\ \citenamefont {Goldhaber-Gordon}}]{Sharpe2019}%
  \BibitemOpen
  \bibfield  {author} {\bibinfo {author} {\bibfnamefont {A.~L.}\ \bibnamefont {Sharpe}}, \bibinfo {author} {\bibfnamefont {E.~J.}\ \bibnamefont {Fox}}, \bibinfo {author} {\bibfnamefont {A.~W.}\ \bibnamefont {Barnard}}, \bibinfo {author} {\bibfnamefont {J.}~\bibnamefont {Finney}}, \bibinfo {author} {\bibfnamefont {K.}~\bibnamefont {Watanabe}}, \bibinfo {author} {\bibfnamefont {T.}~\bibnamefont {Taniguchi}}, \bibinfo {author} {\bibfnamefont {M.}~\bibnamefont {Kastner}},\ and\ \bibinfo {author} {\bibfnamefont {D.}~\bibnamefont {Goldhaber-Gordon}},\ }\bibfield  {title} {\bibinfo {title} {Emergent ferromagnetism near three-quarters filling in twisted bilayer graphene},\ }\href {https://doi.org/10.1126/science.aaw3780} {\bibfield  {journal} {\bibinfo  {journal} {Science}\ }\textbf {\bibinfo {volume} {365}},\ \bibinfo {pages} {605} (\bibinfo {year} {2019})}\BibitemShut {NoStop}%
\bibitem [{\citenamefont {Jiang}\ \emph {et~al.}(2019)\citenamefont {Jiang}, \citenamefont {Lai}, \citenamefont {Watanabe}, \citenamefont {Taniguchi}, \citenamefont {Haule}, \citenamefont {Mao},\ and\ \citenamefont {Andrei}}]{Jiang2019}%
  \BibitemOpen
  \bibfield  {author} {\bibinfo {author} {\bibfnamefont {Y.}~\bibnamefont {Jiang}}, \bibinfo {author} {\bibfnamefont {X.}~\bibnamefont {Lai}}, \bibinfo {author} {\bibfnamefont {K.}~\bibnamefont {Watanabe}}, \bibinfo {author} {\bibfnamefont {T.}~\bibnamefont {Taniguchi}}, \bibinfo {author} {\bibfnamefont {K.}~\bibnamefont {Haule}}, \bibinfo {author} {\bibfnamefont {J.}~\bibnamefont {Mao}},\ and\ \bibinfo {author} {\bibfnamefont {E.~Y.}\ \bibnamefont {Andrei}},\ }\bibfield  {title} {\bibinfo {title} {Charge order and broken rotational symmetry in magic-angle twisted bilayer graphene},\ }\href {https://doi.org/10.1038/s41586-019-1460-4} {\bibfield  {journal} {\bibinfo  {journal} {Nature}\ }\textbf {\bibinfo {volume} {573}},\ \bibinfo {pages} {91} (\bibinfo {year} {2019})}\BibitemShut {NoStop}%
\bibitem [{\citenamefont {Yankowitz}\ \emph {et~al.}(2019)\citenamefont {Yankowitz}, \citenamefont {Chen}, \citenamefont {Polshyn}, \citenamefont {Zhang}, \citenamefont {Watanabe}, \citenamefont {Taniguchi}, \citenamefont {Graf}, \citenamefont {Young},\ and\ \citenamefont {Dean}}]{Yankowitz2019}%
  \BibitemOpen
  \bibfield  {author} {\bibinfo {author} {\bibfnamefont {M.}~\bibnamefont {Yankowitz}}, \bibinfo {author} {\bibfnamefont {S.}~\bibnamefont {Chen}}, \bibinfo {author} {\bibfnamefont {H.}~\bibnamefont {Polshyn}}, \bibinfo {author} {\bibfnamefont {Y.}~\bibnamefont {Zhang}}, \bibinfo {author} {\bibfnamefont {K.}~\bibnamefont {Watanabe}}, \bibinfo {author} {\bibfnamefont {T.}~\bibnamefont {Taniguchi}}, \bibinfo {author} {\bibfnamefont {D.}~\bibnamefont {Graf}}, \bibinfo {author} {\bibfnamefont {A.~F.}\ \bibnamefont {Young}},\ and\ \bibinfo {author} {\bibfnamefont {C.~R.}\ \bibnamefont {Dean}},\ }\bibfield  {title} {\bibinfo {title} {Tuning superconductivity in twisted bilayer graphene},\ }\href {https://doi.org/10.1126/science.aav1910} {\bibfield  {journal} {\bibinfo  {journal} {Science}\ }\textbf {\bibinfo {volume} {363}},\ \bibinfo {pages} {1059} (\bibinfo {year} {2019})}\BibitemShut {NoStop}%
\bibitem [{\citenamefont {Wong}\ \emph {et~al.}(2020)\citenamefont {Wong}, \citenamefont {Nuckolls}, \citenamefont {Oh}, \citenamefont {Lian}, \citenamefont {Xie}, \citenamefont {Jeon}, \citenamefont {Watanabe}, \citenamefont {Taniguchi}, \citenamefont {Bernevig},\ and\ \citenamefont {Yazdani}}]{Wong2020}%
  \BibitemOpen
  \bibfield  {author} {\bibinfo {author} {\bibfnamefont {D.}~\bibnamefont {Wong}}, \bibinfo {author} {\bibfnamefont {K.~P.}\ \bibnamefont {Nuckolls}}, \bibinfo {author} {\bibfnamefont {M.}~\bibnamefont {Oh}}, \bibinfo {author} {\bibfnamefont {B.}~\bibnamefont {Lian}}, \bibinfo {author} {\bibfnamefont {Y.}~\bibnamefont {Xie}}, \bibinfo {author} {\bibfnamefont {S.}~\bibnamefont {Jeon}}, \bibinfo {author} {\bibfnamefont {K.}~\bibnamefont {Watanabe}}, \bibinfo {author} {\bibfnamefont {T.}~\bibnamefont {Taniguchi}}, \bibinfo {author} {\bibfnamefont {B.~A.}\ \bibnamefont {Bernevig}},\ and\ \bibinfo {author} {\bibfnamefont {A.}~\bibnamefont {Yazdani}},\ }\bibfield  {title} {\bibinfo {title} {Cascade of electronic transitions in magic-angle twisted bilayer graphene},\ }\href {https://doi.org/10.1038/s41586-020-2339-0} {\bibfield  {journal} {\bibinfo  {journal} {Nature}\ }\textbf {\bibinfo {volume} {582}},\ \bibinfo {pages} {198} (\bibinfo {year} {2020})}\BibitemShut {NoStop}%
\bibitem [{\citenamefont {Zhou}\ \emph {et~al.}(2021)\citenamefont {Zhou}, \citenamefont {Xie}, \citenamefont {Taniguchi}, \citenamefont {Watanabe},\ and\ \citenamefont {Young}}]{Zhou2021}%
  \BibitemOpen
  \bibfield  {author} {\bibinfo {author} {\bibfnamefont {H.}~\bibnamefont {Zhou}}, \bibinfo {author} {\bibfnamefont {T.}~\bibnamefont {Xie}}, \bibinfo {author} {\bibfnamefont {T.}~\bibnamefont {Taniguchi}}, \bibinfo {author} {\bibfnamefont {K.}~\bibnamefont {Watanabe}},\ and\ \bibinfo {author} {\bibfnamefont {A.~F.}\ \bibnamefont {Young}},\ }\bibfield  {title} {\bibinfo {title} {Superconductivity in rhombohedral trilayer graphene},\ }\href {https://doi.org/10.1038/s41586-021-03926-0} {\bibfield  {journal} {\bibinfo  {journal} {Nature}\ }\textbf {\bibinfo {volume} {598}},\ \bibinfo {pages} {434} (\bibinfo {year} {2021})}\BibitemShut {NoStop}%
\bibitem [{\citenamefont {Liu}\ \emph {et~al.}(2021)\citenamefont {Liu}, \citenamefont {Wang}, \citenamefont {Watanabe}, \citenamefont {Taniguchi}, \citenamefont {Vafek},\ and\ \citenamefont {Li}}]{Liu2021}%
  \BibitemOpen
  \bibfield  {author} {\bibinfo {author} {\bibfnamefont {X.}~\bibnamefont {Liu}}, \bibinfo {author} {\bibfnamefont {Z.}~\bibnamefont {Wang}}, \bibinfo {author} {\bibfnamefont {K.}~\bibnamefont {Watanabe}}, \bibinfo {author} {\bibfnamefont {T.}~\bibnamefont {Taniguchi}}, \bibinfo {author} {\bibfnamefont {O.}~\bibnamefont {Vafek}},\ and\ \bibinfo {author} {\bibfnamefont {J.}~\bibnamefont {Li}},\ }\bibfield  {title} {\bibinfo {title} {Tuning electron correlation in magic-angle twisted bilayer graphene using {C}oulomb screening},\ }\href {https://doi.org/10.1126/science.abb8754} {\bibfield  {journal} {\bibinfo  {journal} {Science}\ }\textbf {\bibinfo {volume} {371}},\ \bibinfo {pages} {1261} (\bibinfo {year} {2021})}\BibitemShut {NoStop}%
\bibitem [{\citenamefont {Chou}\ \emph {et~al.}(2022{\natexlab{a}})\citenamefont {Chou}, \citenamefont {Wu},\ and\ \citenamefont {Das~Sarma}}]{Chou2022}%
  \BibitemOpen
  \bibfield  {author} {\bibinfo {author} {\bibfnamefont {Y.-Z.}\ \bibnamefont {Chou}}, \bibinfo {author} {\bibfnamefont {F.}~\bibnamefont {Wu}},\ and\ \bibinfo {author} {\bibfnamefont {S.}~\bibnamefont {Das~Sarma}},\ }\bibfield  {title} {\bibinfo {title} {Enhanced superconductivity through virtual tunneling in {B}ernal bilayer graphene coupled to {WSe$_2$}},\ }\href {https://doi.org/10.1103/PhysRevB.106.L180502} {\bibfield  {journal} {\bibinfo  {journal} {Phys. Rev. B}\ }\textbf {\bibinfo {volume} {106}},\ \bibinfo {pages} {L180502} (\bibinfo {year} {2022}{\natexlab{a}})}\BibitemShut {NoStop}%
\bibitem [{\citenamefont {Po}\ \emph {et~al.}(2018)\citenamefont {Po}, \citenamefont {Zou}, \citenamefont {Vishwanath},\ and\ \citenamefont {Senthil}}]{Po2018}%
  \BibitemOpen
  \bibfield  {author} {\bibinfo {author} {\bibfnamefont {H.~C.}\ \bibnamefont {Po}}, \bibinfo {author} {\bibfnamefont {L.}~\bibnamefont {Zou}}, \bibinfo {author} {\bibfnamefont {A.}~\bibnamefont {Vishwanath}},\ and\ \bibinfo {author} {\bibfnamefont {T.}~\bibnamefont {Senthil}},\ }\bibfield  {title} {\bibinfo {title} {Origin of {M}ott insulating behavior and superconductivity in twisted bilayer graphene},\ }\href {https://doi.org/10.1103/PhysRevX.8.031089} {\bibfield  {journal} {\bibinfo  {journal} {Phys. Rev. X}\ }\textbf {\bibinfo {volume} {8}},\ \bibinfo {pages} {031089} (\bibinfo {year} {2018})}\BibitemShut {NoStop}%
\bibitem [{\citenamefont {Xu}\ and\ \citenamefont {Balents}(2018)}]{Xu2018}%
  \BibitemOpen
  \bibfield  {author} {\bibinfo {author} {\bibfnamefont {C.}~\bibnamefont {Xu}}\ and\ \bibinfo {author} {\bibfnamefont {L.}~\bibnamefont {Balents}},\ }\bibfield  {title} {\bibinfo {title} {Topological superconductivity in twisted multilayer graphene},\ }\href {https://doi.org/10.1103/PhysRevLett.121.087001} {\bibfield  {journal} {\bibinfo  {journal} {Phys. Rev. Lett.}\ }\textbf {\bibinfo {volume} {121}},\ \bibinfo {pages} {087001} (\bibinfo {year} {2018})}\BibitemShut {NoStop}%
\bibitem [{\citenamefont {Isobe}\ \emph {et~al.}(2018)\citenamefont {Isobe}, \citenamefont {Yuan},\ and\ \citenamefont {Fu}}]{Isobe2018}%
  \BibitemOpen
  \bibfield  {author} {\bibinfo {author} {\bibfnamefont {H.}~\bibnamefont {Isobe}}, \bibinfo {author} {\bibfnamefont {N.~F.}\ \bibnamefont {Yuan}},\ and\ \bibinfo {author} {\bibfnamefont {L.}~\bibnamefont {Fu}},\ }\bibfield  {title} {\bibinfo {title} {Unconventional superconductivity and density waves in twisted bilayer graphene},\ }\href {https://doi.org/10.1103/PhysRevX.8.041041} {\bibfield  {journal} {\bibinfo  {journal} {Phys. Rev. X}\ }\textbf {\bibinfo {volume} {8}},\ \bibinfo {pages} {041041} (\bibinfo {year} {2018})}\BibitemShut {NoStop}%
\bibitem [{\citenamefont {Chou}\ \emph {et~al.}(2022{\natexlab{b}})\citenamefont {Chou}, \citenamefont {Wu}, \citenamefont {Sau},\ and\ \citenamefont {Das~Sarma}}]{Chou2022_2}%
  \BibitemOpen
  \bibfield  {author} {\bibinfo {author} {\bibfnamefont {Y.-Z.}\ \bibnamefont {Chou}}, \bibinfo {author} {\bibfnamefont {F.}~\bibnamefont {Wu}}, \bibinfo {author} {\bibfnamefont {J.~D.}\ \bibnamefont {Sau}},\ and\ \bibinfo {author} {\bibfnamefont {S.}~\bibnamefont {Das~Sarma}},\ }\bibfield  {title} {\bibinfo {title} {Acoustic-phonon-mediated superconductivity in {B}ernal bilayer graphene},\ }\href {https://doi.org/10.1103/PhysRevB.105.L100503} {\bibfield  {journal} {\bibinfo  {journal} {Phys. Rev. B}\ }\textbf {\bibinfo {volume} {105}},\ \bibinfo {pages} {L100503} (\bibinfo {year} {2022}{\natexlab{b}})}\BibitemShut {NoStop}%
\bibitem [{\citenamefont {Mao}\ \emph {et~al.}(2023)\citenamefont {Mao}, \citenamefont {Guerci},\ and\ \citenamefont {Mora}}]{mao2023supermoire}%
  \BibitemOpen
  \bibfield  {author} {\bibinfo {author} {\bibfnamefont {Y.}~\bibnamefont {Mao}}, \bibinfo {author} {\bibfnamefont {D.}~\bibnamefont {Guerci}},\ and\ \bibinfo {author} {\bibfnamefont {C.}~\bibnamefont {Mora}},\ }\bibfield  {title} {\bibinfo {title} {Supermoir\'e low-energy effective theory of twisted trilayer graphene},\ }\href {https://doi.org/10.1103/PhysRevB.107.125423} {\bibfield  {journal} {\bibinfo  {journal} {Phys. Rev. B}\ }\textbf {\bibinfo {volume} {107}},\ \bibinfo {pages} {125423} (\bibinfo {year} {2023})}\BibitemShut {NoStop}%
\bibitem [{\citenamefont {Guerci}\ \emph {et~al.}(2024{\natexlab{a}})\citenamefont {Guerci}, \citenamefont {Mao},\ and\ \citenamefont {Mora}}]{guerci2024chern}%
  \BibitemOpen
  \bibfield  {author} {\bibinfo {author} {\bibfnamefont {D.}~\bibnamefont {Guerci}}, \bibinfo {author} {\bibfnamefont {Y.}~\bibnamefont {Mao}},\ and\ \bibinfo {author} {\bibfnamefont {C.}~\bibnamefont {Mora}},\ }\bibfield  {title} {\bibinfo {title} {Chern mosaic and ideal flat bands in equal-twist trilayer graphene},\ }\href {https://doi.org/10.1103/PhysRevResearch.6.L022025} {\bibfield  {journal} {\bibinfo  {journal} {Phys. Rev. Res.}\ }\textbf {\bibinfo {volume} {6}},\ \bibinfo {pages} {L022025} (\bibinfo {year} {2024}{\natexlab{a}})}\BibitemShut {NoStop}%
\bibitem [{\citenamefont {Guerci}\ \emph {et~al.}(2024{\natexlab{b}})\citenamefont {Guerci}, \citenamefont {Mao},\ and\ \citenamefont {Mora}}]{guerci2024nature}%
  \BibitemOpen
  \bibfield  {author} {\bibinfo {author} {\bibfnamefont {D.}~\bibnamefont {Guerci}}, \bibinfo {author} {\bibfnamefont {Y.}~\bibnamefont {Mao}},\ and\ \bibinfo {author} {\bibfnamefont {C.}~\bibnamefont {Mora}},\ }\bibfield  {title} {\bibinfo {title} {Nature of even and odd magic angles in helical twisted trilayer graphene},\ }\href {https://doi.org/10.1103/PhysRevB.109.205411} {\bibfield  {journal} {\bibinfo  {journal} {Phys. Rev. B}\ }\textbf {\bibinfo {volume} {109}},\ \bibinfo {pages} {205411} (\bibinfo {year} {2024}{\natexlab{b}})}\BibitemShut {NoStop}%
\bibitem [{\citenamefont {Li}\ \emph {et~al.}(2024)\citenamefont {Li}, \citenamefont {Xu}, \citenamefont {Li}, \citenamefont {Li}, \citenamefont {Li}, \citenamefont {Watanabe}, \citenamefont {Taniguchi}, \citenamefont {Tong}, \citenamefont {Shen}, \citenamefont {Lu} \emph {et~al.}}]{Li2024}%
  \BibitemOpen
  \bibfield  {author} {\bibinfo {author} {\bibfnamefont {C.}~\bibnamefont {Li}}, \bibinfo {author} {\bibfnamefont {F.}~\bibnamefont {Xu}}, \bibinfo {author} {\bibfnamefont {B.}~\bibnamefont {Li}}, \bibinfo {author} {\bibfnamefont {J.}~\bibnamefont {Li}}, \bibinfo {author} {\bibfnamefont {G.}~\bibnamefont {Li}}, \bibinfo {author} {\bibfnamefont {K.}~\bibnamefont {Watanabe}}, \bibinfo {author} {\bibfnamefont {T.}~\bibnamefont {Taniguchi}}, \bibinfo {author} {\bibfnamefont {B.}~\bibnamefont {Tong}}, \bibinfo {author} {\bibfnamefont {J.}~\bibnamefont {Shen}}, \bibinfo {author} {\bibfnamefont {L.}~\bibnamefont {Lu}}, \emph {et~al.},\ }\bibfield  {title} {\bibinfo {title} {Tunable superconductivity in electron- and hole-doped {B}ernal bilayer graphene},\ }\href {https://doi.org/10.1038/s41586-024-07584-w} {\bibfield  {journal} {\bibinfo  {journal} {Nature}\ }\textbf {\bibinfo {volume} {631}},\ \bibinfo {pages} {300} (\bibinfo {year} {2024})}\BibitemShut {NoStop}%
\bibitem [{\citenamefont {Zhou}\ \emph {et~al.}(2022)\citenamefont {Zhou}, \citenamefont {Holleis}, \citenamefont {Saito}, \citenamefont {Cohen}, \citenamefont {Huynh}, \citenamefont {Patterson}, \citenamefont {Yang}, \citenamefont {Taniguchi}, \citenamefont {Watanabe},\ and\ \citenamefont {Young}}]{Zhou2022}%
  \BibitemOpen
  \bibfield  {author} {\bibinfo {author} {\bibfnamefont {H.}~\bibnamefont {Zhou}}, \bibinfo {author} {\bibfnamefont {L.}~\bibnamefont {Holleis}}, \bibinfo {author} {\bibfnamefont {Y.}~\bibnamefont {Saito}}, \bibinfo {author} {\bibfnamefont {L.}~\bibnamefont {Cohen}}, \bibinfo {author} {\bibfnamefont {W.}~\bibnamefont {Huynh}}, \bibinfo {author} {\bibfnamefont {C.~L.}\ \bibnamefont {Patterson}}, \bibinfo {author} {\bibfnamefont {F.}~\bibnamefont {Yang}}, \bibinfo {author} {\bibfnamefont {T.}~\bibnamefont {Taniguchi}}, \bibinfo {author} {\bibfnamefont {K.}~\bibnamefont {Watanabe}},\ and\ \bibinfo {author} {\bibfnamefont {A.~F.}\ \bibnamefont {Young}},\ }\bibfield  {title} {\bibinfo {title} {Isospin magnetism and spin-polarized superconductivity in {B}ernal bilayer graphene},\ }\href {https://doi.org/10.1126/science.abm8386} {\bibfield  {journal} {\bibinfo  {journal} {Science}\ }\textbf {\bibinfo {volume} {375}},\ \bibinfo {pages} {774} (\bibinfo {year} {2022})}\BibitemShut {NoStop}%
\bibitem [{\citenamefont {Yang}\ \emph {et~al.}(2025)\citenamefont {Yang}, \citenamefont {Shi}, \citenamefont {Ye}, \citenamefont {Yoon}, \citenamefont {Lu}, \citenamefont {Kakani}, \citenamefont {Han}, \citenamefont {Seo}, \citenamefont {Shi}, \citenamefont {Watanabe} \emph {et~al.}}]{Yang2025}%
  \BibitemOpen
  \bibfield  {author} {\bibinfo {author} {\bibfnamefont {J.}~\bibnamefont {Yang}}, \bibinfo {author} {\bibfnamefont {X.}~\bibnamefont {Shi}}, \bibinfo {author} {\bibfnamefont {S.}~\bibnamefont {Ye}}, \bibinfo {author} {\bibfnamefont {C.}~\bibnamefont {Yoon}}, \bibinfo {author} {\bibfnamefont {Z.}~\bibnamefont {Lu}}, \bibinfo {author} {\bibfnamefont {V.}~\bibnamefont {Kakani}}, \bibinfo {author} {\bibfnamefont {T.}~\bibnamefont {Han}}, \bibinfo {author} {\bibfnamefont {J.}~\bibnamefont {Seo}}, \bibinfo {author} {\bibfnamefont {L.}~\bibnamefont {Shi}}, \bibinfo {author} {\bibfnamefont {K.}~\bibnamefont {Watanabe}}, \emph {et~al.},\ }\bibfield  {title} {\bibinfo {title} {Impact of spin--orbit coupling on superconductivity in rhombohedral graphene},\ }\href {https://doi.org/10.1038/s41563-025-02156-3} {\bibfield  {journal} {\bibinfo  {journal} {Nat. Mater.}\ }\textbf {\bibinfo {volume} {24}},\ \bibinfo {pages} {1058} (\bibinfo {year} {2025})}\BibitemShut {NoStop}%
\bibitem [{\citenamefont {Chatterjee}\ \emph {et~al.}(2022)\citenamefont {Chatterjee}, \citenamefont {Wang}, \citenamefont {Berg},\ and\ \citenamefont {Zaletel}}]{Chatterjee2022}%
  \BibitemOpen
  \bibfield  {author} {\bibinfo {author} {\bibfnamefont {S.}~\bibnamefont {Chatterjee}}, \bibinfo {author} {\bibfnamefont {T.}~\bibnamefont {Wang}}, \bibinfo {author} {\bibfnamefont {E.}~\bibnamefont {Berg}},\ and\ \bibinfo {author} {\bibfnamefont {M.~P.}\ \bibnamefont {Zaletel}},\ }\bibfield  {title} {\bibinfo {title} {Inter-valley coherent order and isospin fluctuation mediated superconductivity in rhombohedral trilayer graphene},\ }\href {https://doi.org/10.1038/s41467-022-33561-w} {\bibfield  {journal} {\bibinfo  {journal} {Nat. Commun.}\ }\textbf {\bibinfo {volume} {13}},\ \bibinfo {pages} {6013} (\bibinfo {year} {2022})}\BibitemShut {NoStop}%
\bibitem [{\citenamefont {Zhumagulov}\ \emph {et~al.}(2024)\citenamefont {Zhumagulov}, \citenamefont {Kochan},\ and\ \citenamefont {Fabian}}]{Zhumagulov2024}%
  \BibitemOpen
  \bibfield  {author} {\bibinfo {author} {\bibfnamefont {Y.}~\bibnamefont {Zhumagulov}}, \bibinfo {author} {\bibfnamefont {D.}~\bibnamefont {Kochan}},\ and\ \bibinfo {author} {\bibfnamefont {J.}~\bibnamefont {Fabian}},\ }\bibfield  {title} {\bibinfo {title} {Emergent correlated phases in rhombohedral trilayer graphene induced by proximity spin-orbit and exchange coupling},\ }\href {https://doi.org/10.1103/PhysRevLett.132.186401} {\bibfield  {journal} {\bibinfo  {journal} {Phys. Rev. Lett.}\ }\textbf {\bibinfo {volume} {132}},\ \bibinfo {pages} {186401} (\bibinfo {year} {2024})}\BibitemShut {NoStop}%
\bibitem [{\citenamefont {Arora}\ \emph {et~al.}(2020)\citenamefont {Arora}, \citenamefont {Polski}, \citenamefont {Zhang}, \citenamefont {Thomson}, \citenamefont {Choi}, \citenamefont {Kim}, \citenamefont {Lin}, \citenamefont {Wilson}, \citenamefont {Xu}, \citenamefont {Chu} \emph {et~al.}}]{Arora2020}%
  \BibitemOpen
  \bibfield  {author} {\bibinfo {author} {\bibfnamefont {H.~S.}\ \bibnamefont {Arora}}, \bibinfo {author} {\bibfnamefont {R.}~\bibnamefont {Polski}}, \bibinfo {author} {\bibfnamefont {Y.}~\bibnamefont {Zhang}}, \bibinfo {author} {\bibfnamefont {A.}~\bibnamefont {Thomson}}, \bibinfo {author} {\bibfnamefont {Y.}~\bibnamefont {Choi}}, \bibinfo {author} {\bibfnamefont {H.}~\bibnamefont {Kim}}, \bibinfo {author} {\bibfnamefont {Z.}~\bibnamefont {Lin}}, \bibinfo {author} {\bibfnamefont {I.~Z.}\ \bibnamefont {Wilson}}, \bibinfo {author} {\bibfnamefont {X.}~\bibnamefont {Xu}}, \bibinfo {author} {\bibfnamefont {J.-H.}\ \bibnamefont {Chu}}, \emph {et~al.},\ }\bibfield  {title} {\bibinfo {title} {Superconductivity in metallic twisted bilayer graphene stabilized by {WSe$_2$}},\ }\href {https://doi.org/10.1038/s41586-020-2473-8} {\bibfield  {journal} {\bibinfo  {journal} {Nature}\ }\textbf {\bibinfo {volume} {583}},\ \bibinfo {pages} {379} (\bibinfo {year} {2020})}\BibitemShut {NoStop}%
\bibitem [{\citenamefont {Zhang}\ \emph {et~al.}(2023)\citenamefont {Zhang}, \citenamefont {Polski}, \citenamefont {Thomson}, \citenamefont {Lantagne-Hurtubise}, \citenamefont {Lewandowski}, \citenamefont {Zhou}, \citenamefont {Watanabe}, \citenamefont {Taniguchi}, \citenamefont {Alicea},\ and\ \citenamefont {Nadj-Perge}}]{Zhang2023}%
  \BibitemOpen
  \bibfield  {author} {\bibinfo {author} {\bibfnamefont {Y.}~\bibnamefont {Zhang}}, \bibinfo {author} {\bibfnamefont {R.}~\bibnamefont {Polski}}, \bibinfo {author} {\bibfnamefont {A.}~\bibnamefont {Thomson}}, \bibinfo {author} {\bibfnamefont {{\'E}.}~\bibnamefont {Lantagne-Hurtubise}}, \bibinfo {author} {\bibfnamefont {C.}~\bibnamefont {Lewandowski}}, \bibinfo {author} {\bibfnamefont {H.}~\bibnamefont {Zhou}}, \bibinfo {author} {\bibfnamefont {K.}~\bibnamefont {Watanabe}}, \bibinfo {author} {\bibfnamefont {T.}~\bibnamefont {Taniguchi}}, \bibinfo {author} {\bibfnamefont {J.}~\bibnamefont {Alicea}},\ and\ \bibinfo {author} {\bibfnamefont {S.}~\bibnamefont {Nadj-Perge}},\ }\bibfield  {title} {\bibinfo {title} {Enhanced superconductivity in spin--orbit proximitized bilayer graphene},\ }\href {https://doi.org/10.1038/s41586-022-05446-x} {\bibfield  {journal} {\bibinfo  {journal} {Nature}\ }\textbf {\bibinfo {volume} {613}},\ \bibinfo {pages} {268} (\bibinfo {year} {2023})}\BibitemShut {NoStop}%
\bibitem [{\citenamefont {Island}\ \emph {et~al.}(2019)\citenamefont {Island}, \citenamefont {Cui}, \citenamefont {Lewandowski}, \citenamefont {Khoo}, \citenamefont {Spanton}, \citenamefont {Zhou}, \citenamefont {Rhodes}, \citenamefont {Hone}, \citenamefont {Taniguchi}, \citenamefont {Watanabe}, \citenamefont {Levitov}, \citenamefont {Zaletel},\ and\ \citenamefont {Young}}]{Island2019}%
  \BibitemOpen
  \bibfield  {author} {\bibinfo {author} {\bibfnamefont {J.~O.}\ \bibnamefont {Island}}, \bibinfo {author} {\bibfnamefont {X.}~\bibnamefont {Cui}}, \bibinfo {author} {\bibfnamefont {C.}~\bibnamefont {Lewandowski}}, \bibinfo {author} {\bibfnamefont {J.~Y.}\ \bibnamefont {Khoo}}, \bibinfo {author} {\bibfnamefont {E.~M.}\ \bibnamefont {Spanton}}, \bibinfo {author} {\bibfnamefont {H.}~\bibnamefont {Zhou}}, \bibinfo {author} {\bibfnamefont {D.}~\bibnamefont {Rhodes}}, \bibinfo {author} {\bibfnamefont {J.~C.}\ \bibnamefont {Hone}}, \bibinfo {author} {\bibfnamefont {T.}~\bibnamefont {Taniguchi}}, \bibinfo {author} {\bibfnamefont {K.}~\bibnamefont {Watanabe}}, \bibinfo {author} {\bibfnamefont {L.~S.}\ \bibnamefont {Levitov}}, \bibinfo {author} {\bibfnamefont {M.~P.}\ \bibnamefont {Zaletel}},\ and\ \bibinfo {author} {\bibfnamefont {A.~F.}\ \bibnamefont {Young}},\ }\bibfield  {title} {\bibinfo {title} {Spin--orbit-driven band inversion in bilayer graphene by the van der {W}aals proximity effect},\ }\href {https://doi.org/10.1038/s41586-019-1304-2} {\bibfield  {journal} {\bibinfo  {journal} {Nature}\ }\textbf {\bibinfo {volume} {571}},\ \bibinfo {pages} {85} (\bibinfo {year} {2019})}\BibitemShut {NoStop}%
\bibitem [{\citenamefont {Wang}\ \emph {et~al.}(2015)\citenamefont {Wang}, \citenamefont {Ki}, \citenamefont {Chen}, \citenamefont {Berger}, \citenamefont {MacDonald},\ and\ \citenamefont {Morpurgo}}]{Wang2015}%
  \BibitemOpen
  \bibfield  {author} {\bibinfo {author} {\bibfnamefont {Z.}~\bibnamefont {Wang}}, \bibinfo {author} {\bibfnamefont {D.-K.}\ \bibnamefont {Ki}}, \bibinfo {author} {\bibfnamefont {H.}~\bibnamefont {Chen}}, \bibinfo {author} {\bibfnamefont {H.}~\bibnamefont {Berger}}, \bibinfo {author} {\bibfnamefont {A.~H.}\ \bibnamefont {MacDonald}},\ and\ \bibinfo {author} {\bibfnamefont {A.~F.}\ \bibnamefont {Morpurgo}},\ }\bibfield  {title} {\bibinfo {title} {Strong interface-induced spin--orbit interaction in graphene on {WS$_2$}},\ }\href {https://doi.org/10.1038/ncomms9339} {\bibfield  {journal} {\bibinfo  {journal} {Nat. Commun.}\ }\textbf {\bibinfo {volume} {6}},\ \bibinfo {pages} {8339} (\bibinfo {year} {2015})}\BibitemShut {NoStop}%
\bibitem [{\citenamefont {Wang}\ \emph {et~al.}(2016)\citenamefont {Wang}, \citenamefont {Ki}, \citenamefont {Khoo}, \citenamefont {Mauro}, \citenamefont {Berger}, \citenamefont {Levitov},\ and\ \citenamefont {Morpurgo}}]{Wang2016}%
  \BibitemOpen
  \bibfield  {author} {\bibinfo {author} {\bibfnamefont {Z.}~\bibnamefont {Wang}}, \bibinfo {author} {\bibfnamefont {D.-K.}\ \bibnamefont {Ki}}, \bibinfo {author} {\bibfnamefont {J.~Y.}\ \bibnamefont {Khoo}}, \bibinfo {author} {\bibfnamefont {D.}~\bibnamefont {Mauro}}, \bibinfo {author} {\bibfnamefont {H.}~\bibnamefont {Berger}}, \bibinfo {author} {\bibfnamefont {L.~S.}\ \bibnamefont {Levitov}},\ and\ \bibinfo {author} {\bibfnamefont {A.~F.}\ \bibnamefont {Morpurgo}},\ }\bibfield  {title} {\bibinfo {title} {Origin and magnitude of `designer' spin-orbit interaction in graphene on semiconducting transition metal dichalcogenides},\ }\href {https://doi.org/10.1103/PhysRevX.6.041020} {\bibfield  {journal} {\bibinfo  {journal} {Phys. Rev. X}\ }\textbf {\bibinfo {volume} {6}},\ \bibinfo {pages} {041020} (\bibinfo {year} {2016})}\BibitemShut {NoStop}%
\bibitem [{\citenamefont {Wang}\ \emph {et~al.}(2019)\citenamefont {Wang}, \citenamefont {Che}, \citenamefont {Cao}, \citenamefont {Lyu}, \citenamefont {Watanabe}, \citenamefont {Taniguchi}, \citenamefont {Lau},\ and\ \citenamefont {Bockrath}}]{Wang2019}%
  \BibitemOpen
  \bibfield  {author} {\bibinfo {author} {\bibfnamefont {D.}~\bibnamefont {Wang}}, \bibinfo {author} {\bibfnamefont {S.}~\bibnamefont {Che}}, \bibinfo {author} {\bibfnamefont {G.}~\bibnamefont {Cao}}, \bibinfo {author} {\bibfnamefont {R.}~\bibnamefont {Lyu}}, \bibinfo {author} {\bibfnamefont {K.}~\bibnamefont {Watanabe}}, \bibinfo {author} {\bibfnamefont {T.}~\bibnamefont {Taniguchi}}, \bibinfo {author} {\bibfnamefont {C.~N.}\ \bibnamefont {Lau}},\ and\ \bibinfo {author} {\bibfnamefont {M.}~\bibnamefont {Bockrath}},\ }\bibfield  {title} {\bibinfo {title} {Quantum {H}all effect measurement of spin--orbit coupling strengths in ultraclean bilayer graphene/{WSe$_2$} heterostructures},\ }\href {https://doi.org/10.1021/acs.nanolett.9b02445} {\bibfield  {journal} {\bibinfo  {journal} {Nano Lett.}\ }\textbf {\bibinfo {volume} {19}},\ \bibinfo {pages} {7028} (\bibinfo {year} {2019})}\BibitemShut {NoStop}%
\bibitem [{\citenamefont {Chen}\ \emph {et~al.}(2021)\citenamefont {Chen}, \citenamefont {He}, \citenamefont {Zhang}, \citenamefont {Hsieh}, \citenamefont {Fei}, \citenamefont {Watanabe}, \citenamefont {Taniguchi}, \citenamefont {Cobden}, \citenamefont {Xu}, \citenamefont {Dean},\ and\ \citenamefont {Yankowitz}}]{Chen2021}%
  \BibitemOpen
  \bibfield  {author} {\bibinfo {author} {\bibfnamefont {S.}~\bibnamefont {Chen}}, \bibinfo {author} {\bibfnamefont {M.}~\bibnamefont {He}}, \bibinfo {author} {\bibfnamefont {Y.-H.}\ \bibnamefont {Zhang}}, \bibinfo {author} {\bibfnamefont {V.}~\bibnamefont {Hsieh}}, \bibinfo {author} {\bibfnamefont {Z.}~\bibnamefont {Fei}}, \bibinfo {author} {\bibfnamefont {K.}~\bibnamefont {Watanabe}}, \bibinfo {author} {\bibfnamefont {T.}~\bibnamefont {Taniguchi}}, \bibinfo {author} {\bibfnamefont {D.~H.}\ \bibnamefont {Cobden}}, \bibinfo {author} {\bibfnamefont {X.}~\bibnamefont {Xu}}, \bibinfo {author} {\bibfnamefont {C.~R.}\ \bibnamefont {Dean}},\ and\ \bibinfo {author} {\bibfnamefont {M.}~\bibnamefont {Yankowitz}},\ }\bibfield  {title} {\bibinfo {title} {Electrically tunable correlated and topological states in twisted monolayer--bilayer graphene},\ }\href {https://doi.org/10.1038/s41567-020-01062-6} {\bibfield  {journal} {\bibinfo  {journal} {Nat. Phys.}\ }\textbf {\bibinfo {volume} {17}},\ \bibinfo {pages} {374} (\bibinfo {year} {2021})}\BibitemShut {NoStop}%
\bibitem [{\citenamefont {Polshyn}\ \emph {et~al.}(2020)\citenamefont {Polshyn}, \citenamefont {Zhu}, \citenamefont {Kumar}, \citenamefont {Zhang}, \citenamefont {Yang}, \citenamefont {Tschirhart}, \citenamefont {Serlin}, \citenamefont {Watanabe}, \citenamefont {Taniguchi}, \citenamefont {MacDonald},\ and\ \citenamefont {Young}}]{Polshyn2020}%
  \BibitemOpen
  \bibfield  {author} {\bibinfo {author} {\bibfnamefont {H.}~\bibnamefont {Polshyn}}, \bibinfo {author} {\bibfnamefont {J.}~\bibnamefont {Zhu}}, \bibinfo {author} {\bibfnamefont {M.~A.}\ \bibnamefont {Kumar}}, \bibinfo {author} {\bibfnamefont {Y.}~\bibnamefont {Zhang}}, \bibinfo {author} {\bibfnamefont {F.}~\bibnamefont {Yang}}, \bibinfo {author} {\bibfnamefont {C.~L.}\ \bibnamefont {Tschirhart}}, \bibinfo {author} {\bibfnamefont {M.}~\bibnamefont {Serlin}}, \bibinfo {author} {\bibfnamefont {K.}~\bibnamefont {Watanabe}}, \bibinfo {author} {\bibfnamefont {T.}~\bibnamefont {Taniguchi}}, \bibinfo {author} {\bibfnamefont {A.~H.}\ \bibnamefont {MacDonald}},\ and\ \bibinfo {author} {\bibfnamefont {A.~F.}\ \bibnamefont {Young}},\ }\bibfield  {title} {\bibinfo {title} {Electrical switching of magnetic order in an orbital {C}hern insulator},\ }\href {https://doi.org/10.1038/s41586-020-2963-8} {\bibfield  {journal} {\bibinfo  {journal} {Nature}\ }\textbf {\bibinfo {volume} {588}},\ \bibinfo {pages} {66} (\bibinfo {year} {2020})}\BibitemShut {NoStop}%
\bibitem [{\citenamefont {He}\ \emph {et~al.}(2021)\citenamefont {He}, \citenamefont {Zhang}, \citenamefont {Li}, \citenamefont {Fei}, \citenamefont {Watanabe}, \citenamefont {Taniguchi}, \citenamefont {Xu},\ and\ \citenamefont {Yankowitz}}]{He2021}%
  \BibitemOpen
  \bibfield  {author} {\bibinfo {author} {\bibfnamefont {M.}~\bibnamefont {He}}, \bibinfo {author} {\bibfnamefont {Y.-H.}\ \bibnamefont {Zhang}}, \bibinfo {author} {\bibfnamefont {Y.}~\bibnamefont {Li}}, \bibinfo {author} {\bibfnamefont {Z.}~\bibnamefont {Fei}}, \bibinfo {author} {\bibfnamefont {K.}~\bibnamefont {Watanabe}}, \bibinfo {author} {\bibfnamefont {T.}~\bibnamefont {Taniguchi}}, \bibinfo {author} {\bibfnamefont {X.}~\bibnamefont {Xu}},\ and\ \bibinfo {author} {\bibfnamefont {M.}~\bibnamefont {Yankowitz}},\ }\bibfield  {title} {\bibinfo {title} {Competing correlated states and abundant orbital magnetism in twisted monolayer-bilayer graphene},\ }\href {https://doi.org/10.1038/s41467-021-25044-1} {\bibfield  {journal} {\bibinfo  {journal} {Nat. Commun.}\ }\textbf {\bibinfo {volume} {12}},\ \bibinfo {pages} {4727} (\bibinfo {year} {2021})}\BibitemShut {NoStop}%
\bibitem [{\citenamefont {Polshyn}\ \emph {et~al.}(2022)\citenamefont {Polshyn}, \citenamefont {Zhang}, \citenamefont {Kumar}, \citenamefont {Soejima}, \citenamefont {Ledwith}, \citenamefont {Watanabe}, \citenamefont {Taniguchi}, \citenamefont {Vishwanath}, \citenamefont {Zaletel},\ and\ \citenamefont {Young}}]{Polshyn2022}%
  \BibitemOpen
  \bibfield  {author} {\bibinfo {author} {\bibfnamefont {H.}~\bibnamefont {Polshyn}}, \bibinfo {author} {\bibfnamefont {Y.}~\bibnamefont {Zhang}}, \bibinfo {author} {\bibfnamefont {M.~A.}\ \bibnamefont {Kumar}}, \bibinfo {author} {\bibfnamefont {T.}~\bibnamefont {Soejima}}, \bibinfo {author} {\bibfnamefont {P.}~\bibnamefont {Ledwith}}, \bibinfo {author} {\bibfnamefont {K.}~\bibnamefont {Watanabe}}, \bibinfo {author} {\bibfnamefont {T.}~\bibnamefont {Taniguchi}}, \bibinfo {author} {\bibfnamefont {A.}~\bibnamefont {Vishwanath}}, \bibinfo {author} {\bibfnamefont {M.~P.}\ \bibnamefont {Zaletel}},\ and\ \bibinfo {author} {\bibfnamefont {A.~F.}\ \bibnamefont {Young}},\ }\bibfield  {title} {\bibinfo {title} {Topological charge density waves at half-integer filling of a moir\'e superlattice},\ }\href {https://doi.org/10.1038/s41567-021-01418-6} {\bibfield  {journal} {\bibinfo  {journal} {Nat. Phys.}\ }\textbf {\bibinfo {volume} {18}},\ \bibinfo {pages} {42} (\bibinfo {year} {2022})}\BibitemShut {NoStop}%
\bibitem [{\citenamefont {Xu}\ \emph {et~al.}(2021)\citenamefont {Xu}, \citenamefont {Al~Ezzi}, \citenamefont {Balakrishnan}, \citenamefont {Garcia-Ruiz}, \citenamefont {Tsim}, \citenamefont {Mullan}, \citenamefont {Barrier}, \citenamefont {Xin}, \citenamefont {Piot}, \citenamefont {Taniguchi}, \citenamefont {Watanabe}, \citenamefont {Carvalho}, \citenamefont {Mishchenko}, \citenamefont {Geim}, \citenamefont {Fal'ko}, \citenamefont {Adam}, \citenamefont {Castro~Neto}, \citenamefont {Novoselov},\ and\ \citenamefont {Shi}}]{Xu2021}%
  \BibitemOpen
  \bibfield  {author} {\bibinfo {author} {\bibfnamefont {S.}~\bibnamefont {Xu}}, \bibinfo {author} {\bibfnamefont {M.~M.}\ \bibnamefont {Al~Ezzi}}, \bibinfo {author} {\bibfnamefont {N.}~\bibnamefont {Balakrishnan}}, \bibinfo {author} {\bibfnamefont {A.}~\bibnamefont {Garcia-Ruiz}}, \bibinfo {author} {\bibfnamefont {B.}~\bibnamefont {Tsim}}, \bibinfo {author} {\bibfnamefont {C.}~\bibnamefont {Mullan}}, \bibinfo {author} {\bibfnamefont {J.}~\bibnamefont {Barrier}}, \bibinfo {author} {\bibfnamefont {N.}~\bibnamefont {Xin}}, \bibinfo {author} {\bibfnamefont {B.~A.}\ \bibnamefont {Piot}}, \bibinfo {author} {\bibfnamefont {T.}~\bibnamefont {Taniguchi}}, \bibinfo {author} {\bibfnamefont {K.}~\bibnamefont {Watanabe}}, \bibinfo {author} {\bibfnamefont {A.}~\bibnamefont {Carvalho}}, \bibinfo {author} {\bibfnamefont {A.}~\bibnamefont {Mishchenko}}, \bibinfo {author} {\bibfnamefont {A.~K.}\ \bibnamefont {Geim}}, \bibinfo {author} {\bibfnamefont {V.~I.}\ \bibnamefont {Fal'ko}}, \bibinfo {author} {\bibfnamefont {S.}~\bibnamefont {Adam}}, \bibinfo {author} {\bibfnamefont {A.~H.}\ \bibnamefont {Castro~Neto}}, \bibinfo {author} {\bibfnamefont {K.~S.}\ \bibnamefont {Novoselov}},\ and\ \bibinfo {author} {\bibfnamefont {Y.}~\bibnamefont {Shi}},\ }\bibfield  {title} {\bibinfo {title} {Tunable van {H}ove singularities and correlated states in twisted monolayer--bilayer graphene},\ }\href {https://doi.org/10.1038/s41567-021-01172-9} {\bibfield  {journal} {\bibinfo  {journal} {Nat. Phys.}\ }\textbf {\bibinfo {volume} {17}},\ \bibinfo {pages} {619} (\bibinfo {year} {2021})}\BibitemShut {NoStop}%
\bibitem [{\citenamefont {Su\'arez~Morell}\ \emph {et~al.}(2013)\citenamefont {Su\'arez~Morell}, \citenamefont {Pacheco}, \citenamefont {Chico},\ and\ \citenamefont {Brey}}]{SuarezMorell2013}%
  \BibitemOpen
  \bibfield  {author} {\bibinfo {author} {\bibfnamefont {E.}~\bibnamefont {Su\'arez~Morell}}, \bibinfo {author} {\bibfnamefont {M.}~\bibnamefont {Pacheco}}, \bibinfo {author} {\bibfnamefont {L.}~\bibnamefont {Chico}},\ and\ \bibinfo {author} {\bibfnamefont {L.}~\bibnamefont {Brey}},\ }\bibfield  {title} {\bibinfo {title} {Electronic properties of twisted trilayer graphene},\ }\href {https://doi.org/10.1103/PhysRevB.87.125414} {\bibfield  {journal} {\bibinfo  {journal} {Phys. Rev. B}\ }\textbf {\bibinfo {volume} {87}},\ \bibinfo {pages} {125414} (\bibinfo {year} {2013})}\BibitemShut {NoStop}%
\bibitem [{\citenamefont {Liu}\ \emph {et~al.}(2019)\citenamefont {Liu}, \citenamefont {Ma}, \citenamefont {Gao},\ and\ \citenamefont {Dai}}]{Liu2019}%
  \BibitemOpen
  \bibfield  {author} {\bibinfo {author} {\bibfnamefont {J.}~\bibnamefont {Liu}}, \bibinfo {author} {\bibfnamefont {Z.}~\bibnamefont {Ma}}, \bibinfo {author} {\bibfnamefont {J.}~\bibnamefont {Gao}},\ and\ \bibinfo {author} {\bibfnamefont {X.}~\bibnamefont {Dai}},\ }\bibfield  {title} {\bibinfo {title} {Quantum valley {H}all effect, orbital magnetism, and anomalous {H}all effect in twisted multilayer graphene systems},\ }\href {https://doi.org/10.1103/PhysRevX.9.031021} {\bibfield  {journal} {\bibinfo  {journal} {Phys. Rev. X}\ }\textbf {\bibinfo {volume} {9}},\ \bibinfo {pages} {031021} (\bibinfo {year} {2019})}\BibitemShut {NoStop}%
\bibitem [{\citenamefont {Park}\ \emph {et~al.}(2020)\citenamefont {Park}, \citenamefont {Chittari},\ and\ \citenamefont {Jung}}]{Park2020}%
  \BibitemOpen
  \bibfield  {author} {\bibinfo {author} {\bibfnamefont {Y.}~\bibnamefont {Park}}, \bibinfo {author} {\bibfnamefont {B.~L.}\ \bibnamefont {Chittari}},\ and\ \bibinfo {author} {\bibfnamefont {J.}~\bibnamefont {Jung}},\ }\bibfield  {title} {\bibinfo {title} {Gate-tunable topological flat bands in twisted monolayer-bilayer graphene},\ }\href {https://doi.org/10.1103/PhysRevB.102.035411} {\bibfield  {journal} {\bibinfo  {journal} {Phys. Rev. B}\ }\textbf {\bibinfo {volume} {102}},\ \bibinfo {pages} {035411} (\bibinfo {year} {2020})}\BibitemShut {NoStop}%
\bibitem [{\citenamefont {Rademaker}\ \emph {et~al.}(2020)\citenamefont {Rademaker}, \citenamefont {Protopopov},\ and\ \citenamefont {Abanin}}]{Rademaker2020}%
  \BibitemOpen
  \bibfield  {author} {\bibinfo {author} {\bibfnamefont {L.}~\bibnamefont {Rademaker}}, \bibinfo {author} {\bibfnamefont {I.~V.}\ \bibnamefont {Protopopov}},\ and\ \bibinfo {author} {\bibfnamefont {D.~A.}\ \bibnamefont {Abanin}},\ }\bibfield  {title} {\bibinfo {title} {Topological flat bands and correlated states in twisted monolayer-bilayer graphene},\ }\href {https://doi.org/10.1103/PhysRevResearch.2.033150} {\bibfield  {journal} {\bibinfo  {journal} {Phys. Rev. Res.}\ }\textbf {\bibinfo {volume} {2}},\ \bibinfo {pages} {033150} (\bibinfo {year} {2020})}\BibitemShut {NoStop}%
\bibitem [{\citenamefont {Ma}\ \emph {et~al.}(2021)\citenamefont {Ma}, \citenamefont {Li}, \citenamefont {Zheng}, \citenamefont {Xiao}, \citenamefont {Jiang}, \citenamefont {Gao},\ and\ \citenamefont {Xie}}]{Ma2021}%
  \BibitemOpen
  \bibfield  {author} {\bibinfo {author} {\bibfnamefont {Z.}~\bibnamefont {Ma}}, \bibinfo {author} {\bibfnamefont {S.}~\bibnamefont {Li}}, \bibinfo {author} {\bibfnamefont {Y.-W.}\ \bibnamefont {Zheng}}, \bibinfo {author} {\bibfnamefont {M.-M.}\ \bibnamefont {Xiao}}, \bibinfo {author} {\bibfnamefont {H.}~\bibnamefont {Jiang}}, \bibinfo {author} {\bibfnamefont {J.-H.}\ \bibnamefont {Gao}},\ and\ \bibinfo {author} {\bibfnamefont {X.~C.}\ \bibnamefont {Xie}},\ }\bibfield  {title} {\bibinfo {title} {Topological flat bands in twisted trilayer graphene},\ }\href {https://doi.org/10.1016/j.scib.2020.10.004} {\bibfield  {journal} {\bibinfo  {journal} {Sci. Bull.}\ }\textbf {\bibinfo {volume} {66}},\ \bibinfo {pages} {18} (\bibinfo {year} {2021})}\BibitemShut {NoStop}%
\bibitem [{\citenamefont {Qin}\ \emph {et~al.}(2026)\citenamefont {Qin}, \citenamefont {Wang}, \citenamefont {Kim}, \citenamefont {Watanabe}, \citenamefont {Taniguchi}, \citenamefont {Simon}, \citenamefont {Parameswaran},\ and\ \citenamefont {Polshyn}}]{Qin2026}%
  \BibitemOpen
  \bibfield  {author} {\bibinfo {author} {\bibfnamefont {M.}~\bibnamefont {Qin}}, \bibinfo {author} {\bibfnamefont {Z.}~\bibnamefont {Wang}}, \bibinfo {author} {\bibfnamefont {G.}~\bibnamefont {Kim}}, \bibinfo {author} {\bibfnamefont {K.}~\bibnamefont {Watanabe}}, \bibinfo {author} {\bibfnamefont {T.}~\bibnamefont {Taniguchi}}, \bibinfo {author} {\bibfnamefont {S.~H.}\ \bibnamefont {Simon}}, \bibinfo {author} {\bibfnamefont {S.~A.}\ \bibnamefont {Parameswaran}},\ and\ \bibinfo {author} {\bibfnamefont {H.}~\bibnamefont {Polshyn}},\ }\href@noop {} {\bibinfo {title} {Engineering electrically-switchable quantum anomalous {H}all states by spin-orbit coupling}} (\bibinfo {year} {2026}),\ \Eprint {https://arxiv.org/abs/2606.13651} {arXiv:2606.13651 [cond-mat.mes-hall]} \BibitemShut {NoStop}%
\bibitem [{\citenamefont {Park}\ \emph {et~al.}(2026)\citenamefont {Park}, \citenamefont {Luo}, \citenamefont {Rademaker}, \citenamefont {Smet}, \citenamefont {Scheurer},\ and\ \citenamefont {Classen}}]{Park2026}%
  \BibitemOpen
  \bibfield  {author} {\bibinfo {author} {\bibfnamefont {J.}~\bibnamefont {Park}}, \bibinfo {author} {\bibfnamefont {M.}~\bibnamefont {Luo}}, \bibinfo {author} {\bibfnamefont {L.}~\bibnamefont {Rademaker}}, \bibinfo {author} {\bibfnamefont {J.}~\bibnamefont {Smet}}, \bibinfo {author} {\bibfnamefont {M.~S.}\ \bibnamefont {Scheurer}},\ and\ \bibinfo {author} {\bibfnamefont {L.}~\bibnamefont {Classen}},\ }\bibfield  {title} {\bibinfo {title} {Tuning correlated states of twisted mono-bilayer graphene with proximity-induced spin-orbit coupling},\ }\href {https://doi.org/10.1103/xr1t-173x} {\bibfield  {journal} {\bibinfo  {journal} {Phys. Rev. Res.}\ }\textbf {\bibinfo {volume} {8}},\ \bibinfo {pages} {033225} (\bibinfo {year} {2026})}\BibitemShut {NoStop}%
\bibitem [{\citenamefont {Li}\ and\ \citenamefont {Koshino}(2019)}]{Li2019}%
  \BibitemOpen
  \bibfield  {author} {\bibinfo {author} {\bibfnamefont {Y.}~\bibnamefont {Li}}\ and\ \bibinfo {author} {\bibfnamefont {M.}~\bibnamefont {Koshino}},\ }\bibfield  {title} {\bibinfo {title} {Twist-angle dependence of the proximity spin-orbit coupling in graphene on transition-metal dichalcogenides},\ }\href {https://doi.org/10.1103/PhysRevB.99.075438} {\bibfield  {journal} {\bibinfo  {journal} {Phys. Rev. B}\ }\textbf {\bibinfo {volume} {99}},\ \bibinfo {pages} {075438} (\bibinfo {year} {2019})}\BibitemShut {NoStop}%
\bibitem [{\citenamefont {Naimer}\ \emph {et~al.}(2021)\citenamefont {Naimer}, \citenamefont {Zollner}, \citenamefont {Gmitra},\ and\ \citenamefont {Fabian}}]{Naimer2021}%
  \BibitemOpen
  \bibfield  {author} {\bibinfo {author} {\bibfnamefont {T.}~\bibnamefont {Naimer}}, \bibinfo {author} {\bibfnamefont {K.}~\bibnamefont {Zollner}}, \bibinfo {author} {\bibfnamefont {M.}~\bibnamefont {Gmitra}},\ and\ \bibinfo {author} {\bibfnamefont {J.}~\bibnamefont {Fabian}},\ }\bibfield  {title} {\bibinfo {title} {Twist-angle dependent proximity induced spin-orbit coupling in graphene/transition metal dichalcogenide heterostructures},\ }\href {https://doi.org/10.1103/PhysRevB.104.195156} {\bibfield  {journal} {\bibinfo  {journal} {Phys. Rev. B}\ }\textbf {\bibinfo {volume} {104}},\ \bibinfo {pages} {195156} (\bibinfo {year} {2021})}\BibitemShut {NoStop}%
\bibitem [{\citenamefont {Zollner}\ \emph {et~al.}(2023)\citenamefont {Zollner}, \citenamefont {Jo{\~a}o}, \citenamefont {Nikoli{\'c}},\ and\ \citenamefont {Fabian}}]{Zollner2023}%
  \BibitemOpen
  \bibfield  {author} {\bibinfo {author} {\bibfnamefont {K.}~\bibnamefont {Zollner}}, \bibinfo {author} {\bibfnamefont {S.~M.}\ \bibnamefont {Jo{\~a}o}}, \bibinfo {author} {\bibfnamefont {B.~K.}\ \bibnamefont {Nikoli{\'c}}},\ and\ \bibinfo {author} {\bibfnamefont {J.}~\bibnamefont {Fabian}},\ }\bibfield  {title} {\bibinfo {title} {Twist- and gate-tunable proximity spin-orbit coupling, spin relaxation anisotropy, and charge-to-spin conversion in heterostructures of graphene and transition metal dichalcogenides},\ }\href {https://doi.org/10.1103/PhysRevB.108.235166} {\bibfield  {journal} {\bibinfo  {journal} {Phys. Rev. B}\ }\textbf {\bibinfo {volume} {108}},\ \bibinfo {pages} {235166} (\bibinfo {year} {2023})}\BibitemShut {NoStop}%
\bibitem [{\citenamefont {David}\ \emph {et~al.}(2019)\citenamefont {David}, \citenamefont {Rakyta}, \citenamefont {Korm{\'a}nyos},\ and\ \citenamefont {Burkard}}]{David2019}%
  \BibitemOpen
  \bibfield  {author} {\bibinfo {author} {\bibfnamefont {A.}~\bibnamefont {David}}, \bibinfo {author} {\bibfnamefont {P.}~\bibnamefont {Rakyta}}, \bibinfo {author} {\bibfnamefont {A.}~\bibnamefont {Korm{\'a}nyos}},\ and\ \bibinfo {author} {\bibfnamefont {G.}~\bibnamefont {Burkard}},\ }\bibfield  {title} {\bibinfo {title} {Induced spin-orbit coupling in twisted graphene--transition metal dichalcogenide heterobilayers: Twistronics meets spintronics},\ }\href {https://doi.org/10.1103/PhysRevB.100.085412} {\bibfield  {journal} {\bibinfo  {journal} {Phys. Rev. B}\ }\textbf {\bibinfo {volume} {100}},\ \bibinfo {pages} {085412} (\bibinfo {year} {2019})}\BibitemShut {NoStop}%
\bibitem [{\citenamefont {Tan}\ \emph {et~al.}(2024)\citenamefont {Tan}, \citenamefont {Chou}, \citenamefont {Wu},\ and\ \citenamefont {{Das Sarma}}}]{Tan2024}%
  \BibitemOpen
  \bibfield  {author} {\bibinfo {author} {\bibfnamefont {Y.}~\bibnamefont {Tan}}, \bibinfo {author} {\bibfnamefont {Y.-Z.}\ \bibnamefont {Chou}}, \bibinfo {author} {\bibfnamefont {F.}~\bibnamefont {Wu}},\ and\ \bibinfo {author} {\bibfnamefont {S.}~\bibnamefont {{Das Sarma}}},\ }\bibfield  {title} {\bibinfo {title} {Topological phases, van {H}ove singularities, and spin texture in magic-angle twisted bilayer graphene in the presence of proximity-induced spin-orbit couplings},\ }\href {https://doi.org/10.1103/PhysRevB.110.165406} {\bibfield  {journal} {\bibinfo  {journal} {Phys. Rev. B}\ }\textbf {\bibinfo {volume} {110}},\ \bibinfo {pages} {165406} (\bibinfo {year} {2024})}\BibitemShut {NoStop}%
\bibitem [{\citenamefont {Chou}\ \emph {et~al.}(2024)\citenamefont {Chou}, \citenamefont {Tan}, \citenamefont {Wu},\ and\ \citenamefont {{Das Sarma}}}]{Chou2024}%
  \BibitemOpen
  \bibfield  {author} {\bibinfo {author} {\bibfnamefont {Y.-Z.}\ \bibnamefont {Chou}}, \bibinfo {author} {\bibfnamefont {Y.}~\bibnamefont {Tan}}, \bibinfo {author} {\bibfnamefont {F.}~\bibnamefont {Wu}},\ and\ \bibinfo {author} {\bibfnamefont {S.}~\bibnamefont {{Das Sarma}}},\ }\bibfield  {title} {\bibinfo {title} {Topological flat bands, valley polarization, and interband superconductivity in magic-angle twisted bilayer graphene with proximitized spin-orbit couplings},\ }\href {https://doi.org/10.1103/PhysRevB.110.L041108} {\bibfield  {journal} {\bibinfo  {journal} {Phys. Rev. B}\ }\textbf {\bibinfo {volume} {110}},\ \bibinfo {pages} {L041108} (\bibinfo {year} {2024})}\BibitemShut {NoStop}%
\bibitem [{\citenamefont {Bistritzer}\ and\ \citenamefont {MacDonald}(2011)}]{Bistritzer2011}%
  \BibitemOpen
  \bibfield  {author} {\bibinfo {author} {\bibfnamefont {R.}~\bibnamefont {Bistritzer}}\ and\ \bibinfo {author} {\bibfnamefont {A.~H.}\ \bibnamefont {MacDonald}},\ }\bibfield  {title} {\bibinfo {title} {Moir\'e bands in twisted double-layer graphene},\ }\href {https://doi.org/10.1073/pnas.1108174108} {\bibfield  {journal} {\bibinfo  {journal} {Proc. Natl. Acad. Sci. U.S.A.}\ }\textbf {\bibinfo {volume} {108}},\ \bibinfo {pages} {12233} (\bibinfo {year} {2011})}\BibitemShut {NoStop}%
\bibitem [{\citenamefont {McCann}\ and\ \citenamefont {Koshino}(2013)}]{McCann2013}%
  \BibitemOpen
  \bibfield  {author} {\bibinfo {author} {\bibfnamefont {E.}~\bibnamefont {McCann}}\ and\ \bibinfo {author} {\bibfnamefont {M.}~\bibnamefont {Koshino}},\ }\bibfield  {title} {\bibinfo {title} {The electronic properties of bilayer graphene},\ }\href {https://doi.org/10.1088/0034-4885/76/5/056503} {\bibfield  {journal} {\bibinfo  {journal} {Rep. Prog. Phys.}\ }\textbf {\bibinfo {volume} {76}},\ \bibinfo {pages} {056503} (\bibinfo {year} {2013})}\BibitemShut {NoStop}%
\bibitem [{\citenamefont {Gmitra}\ and\ \citenamefont {Fabian}(2015)}]{Gmitra2015}%
  \BibitemOpen
  \bibfield  {author} {\bibinfo {author} {\bibfnamefont {M.}~\bibnamefont {Gmitra}}\ and\ \bibinfo {author} {\bibfnamefont {J.}~\bibnamefont {Fabian}},\ }\bibfield  {title} {\bibinfo {title} {Graphene on transition-metal dichalcogenides: {A} platform for proximity spin-orbit physics and optospintronics},\ }\href {https://doi.org/10.1103/PhysRevB.92.155403} {\bibfield  {journal} {\bibinfo  {journal} {Phys. Rev. B}\ }\textbf {\bibinfo {volume} {92}},\ \bibinfo {pages} {155403} (\bibinfo {year} {2015})}\BibitemShut {NoStop}%
\bibitem [{\citenamefont {Jung}\ and\ \citenamefont {MacDonald}(2014)}]{Jung2014}%
  \BibitemOpen
  \bibfield  {author} {\bibinfo {author} {\bibfnamefont {J.}~\bibnamefont {Jung}}\ and\ \bibinfo {author} {\bibfnamefont {A.~H.}\ \bibnamefont {MacDonald}},\ }\bibfield  {title} {\bibinfo {title} {Accurate tight-binding models for the $\pi$ bands of bilayer graphene},\ }\href {https://doi.org/10.1103/PhysRevB.89.035405} {\bibfield  {journal} {\bibinfo  {journal} {Phys. Rev. B}\ }\textbf {\bibinfo {volume} {89}},\ \bibinfo {pages} {035405} (\bibinfo {year} {2014})}\BibitemShut {NoStop}%
\bibitem [{\citenamefont {Fukui}\ \emph {et~al.}(2005)\citenamefont {Fukui}, \citenamefont {Hatsugai},\ and\ \citenamefont {Suzuki}}]{Fukui2005}%
  \BibitemOpen
  \bibfield  {author} {\bibinfo {author} {\bibfnamefont {T.}~\bibnamefont {Fukui}}, \bibinfo {author} {\bibfnamefont {Y.}~\bibnamefont {Hatsugai}},\ and\ \bibinfo {author} {\bibfnamefont {H.}~\bibnamefont {Suzuki}},\ }\bibfield  {title} {\bibinfo {title} {{C}hern numbers in discretized {B}rillouin zone: {E}fficient method of computing (spin) {H}all conductances},\ }\href {https://doi.org/10.1143/JPSJ.74.1674} {\bibfield  {journal} {\bibinfo  {journal} {J. Phys. Soc. Jpn.}\ }\textbf {\bibinfo {volume} {74}},\ \bibinfo {pages} {1674} (\bibinfo {year} {2005})}\BibitemShut {NoStop}%
\bibitem [{\citenamefont {Yu}\ \emph {et~al.}(2011)\citenamefont {Yu}, \citenamefont {Qi}, \citenamefont {Bernevig}, \citenamefont {Fang},\ and\ \citenamefont {Dai}}]{Yu2011}%
  \BibitemOpen
  \bibfield  {author} {\bibinfo {author} {\bibfnamefont {R.}~\bibnamefont {Yu}}, \bibinfo {author} {\bibfnamefont {X.~L.}\ \bibnamefont {Qi}}, \bibinfo {author} {\bibfnamefont {A.}~\bibnamefont {Bernevig}}, \bibinfo {author} {\bibfnamefont {Z.}~\bibnamefont {Fang}},\ and\ \bibinfo {author} {\bibfnamefont {X.}~\bibnamefont {Dai}},\ }\bibfield  {title} {\bibinfo {title} {Equivalent expression of $\mathbb{Z}_2$ topological invariant for band insulators using the non-{A}belian {B}erry connection},\ }\href {https://doi.org/10.1103/PhysRevB.84.075119} {\bibfield  {journal} {\bibinfo  {journal} {Phys. Rev. B}\ }\textbf {\bibinfo {volume} {84}},\ \bibinfo {pages} {075119} (\bibinfo {year} {2011})}\BibitemShut {NoStop}%
\bibitem [{\citenamefont {Soluyanov}\ and\ \citenamefont {Vanderbilt}(2011)}]{Soluyanov2011}%
  \BibitemOpen
  \bibfield  {author} {\bibinfo {author} {\bibfnamefont {A.~A.}\ \bibnamefont {Soluyanov}}\ and\ \bibinfo {author} {\bibfnamefont {D.}~\bibnamefont {Vanderbilt}},\ }\bibfield  {title} {\bibinfo {title} {Computing topological invariants without inversion symmetry},\ }\href {https://doi.org/10.1103/PhysRevB.83.235401} {\bibfield  {journal} {\bibinfo  {journal} {Phys. Rev. B}\ }\textbf {\bibinfo {volume} {83}},\ \bibinfo {pages} {235401} (\bibinfo {year} {2011})}\BibitemShut {NoStop}%
\bibitem [{\citenamefont {Chou}\ \emph {et~al.}(2020)\citenamefont {Chou}, \citenamefont {Wu},\ and\ \citenamefont {{Das Sarma}}}]{Chou2020}%
  \BibitemOpen
  \bibfield  {author} {\bibinfo {author} {\bibfnamefont {Y.-Z.}\ \bibnamefont {Chou}}, \bibinfo {author} {\bibfnamefont {F.}~\bibnamefont {Wu}},\ and\ \bibinfo {author} {\bibfnamefont {S.}~\bibnamefont {{Das Sarma}}},\ }\bibfield  {title} {\bibinfo {title} {Hofstadter butterfly and {F}loquet topological insulators in minimally twisted bilayer graphene},\ }\href {https://doi.org/10.1103/PhysRevResearch.2.033271} {\bibfield  {journal} {\bibinfo  {journal} {Phys. Rev. Res.}\ }\textbf {\bibinfo {volume} {2}},\ \bibinfo {pages} {033271} (\bibinfo {year} {2020})}\BibitemShut {NoStop}%
\bibitem [{\citenamefont {Fang}\ \emph {et~al.}(2012)\citenamefont {Fang}, \citenamefont {Gilbert},\ and\ \citenamefont {Bernevig}}]{Fang2012}%
  \BibitemOpen
  \bibfield  {author} {\bibinfo {author} {\bibfnamefont {C.}~\bibnamefont {Fang}}, \bibinfo {author} {\bibfnamefont {M.~J.}\ \bibnamefont {Gilbert}},\ and\ \bibinfo {author} {\bibfnamefont {B.~A.}\ \bibnamefont {Bernevig}},\ }\bibfield  {title} {\bibinfo {title} {Bulk topological invariants in noninteracting point group symmetric insulators},\ }\href {https://doi.org/10.1103/PhysRevB.86.115112} {\bibfield  {journal} {\bibinfo  {journal} {Phys. Rev. B}\ }\textbf {\bibinfo {volume} {86}},\ \bibinfo {pages} {115112} (\bibinfo {year} {2012})}\BibitemShut {NoStop}%
\bibitem [{\citenamefont {Tarnopolsky}\ \emph {et~al.}(2019)\citenamefont {Tarnopolsky}, \citenamefont {Kruchkov},\ and\ \citenamefont {Vishwanath}}]{Tarnopolsky2019}%
  \BibitemOpen
  \bibfield  {author} {\bibinfo {author} {\bibfnamefont {G.}~\bibnamefont {Tarnopolsky}}, \bibinfo {author} {\bibfnamefont {A.~J.}\ \bibnamefont {Kruchkov}},\ and\ \bibinfo {author} {\bibfnamefont {A.}~\bibnamefont {Vishwanath}},\ }\bibfield  {title} {\bibinfo {title} {Origin of magic angles in twisted bilayer graphene},\ }\href {https://doi.org/10.1103/PhysRevLett.122.106405} {\bibfield  {journal} {\bibinfo  {journal} {Phys. Rev. Lett.}\ }\textbf {\bibinfo {volume} {122}},\ \bibinfo {pages} {106405} (\bibinfo {year} {2019})}\BibitemShut {NoStop}%
\bibitem [{\citenamefont {Ledwith}\ \emph {et~al.}(2022)\citenamefont {Ledwith}, \citenamefont {Vishwanath},\ and\ \citenamefont {Khalaf}}]{Ledwith2022}%
  \BibitemOpen
  \bibfield  {author} {\bibinfo {author} {\bibfnamefont {P.~J.}\ \bibnamefont {Ledwith}}, \bibinfo {author} {\bibfnamefont {A.}~\bibnamefont {Vishwanath}},\ and\ \bibinfo {author} {\bibfnamefont {E.}~\bibnamefont {Khalaf}},\ }\bibfield  {title} {\bibinfo {title} {Family of ideal {C}hern flatbands with arbitrary {C}hern number in chiral twisted graphene multilayers},\ }\href {https://doi.org/10.1103/PhysRevLett.128.176404} {\bibfield  {journal} {\bibinfo  {journal} {Phys. Rev. Lett.}\ }\textbf {\bibinfo {volume} {128}},\ \bibinfo {pages} {176404} (\bibinfo {year} {2022})}\BibitemShut {NoStop}%
\end{thebibliography}%

\end{document}